\documentclass[aps,prl,reprint,superscriptaddress,amsmath,amssymb,floatfix]{revtex4-2}

\usepackage{graphicx}
\usepackage{booktabs}
\usepackage{color,xcolor}
\usepackage{colortbl}
\usepackage{mathtools,amsfonts,mathrsfs,bm}
\usepackage{hyperref}
\usepackage{url}

\renewcommand{\thetable}{\arabic{table}}

\newcommand{\ManuscriptTitle}{Reconstruction versus Neighborhood Preservation in Learning Collective Variables from Imbalanced Atomistic Ensembles}

\makeatletter
\newcommand{\supplementalcontents}{%
    \section*{\tocname}%
    \@starttoc{smtoc}%
    \let\sm@addcontentsline\addcontentsline
    \renewcommand{\addcontentsline}[3]{%
        \def\sm@extension{##1}%
        \def\sm@toc{toc}%
        \ifx\sm@extension\sm@toc
            \sm@addcontentsline{smtoc}{##2}{##3}%
        \else
            \sm@addcontentsline{##1}{##2}{##3}%
        \fi
    }%
}
\makeatother

\begin{document}

\title{\ManuscriptTitle}

\author{Yuntao Lu}
\thanks{Correspondence: yuntaolu@math.berkeley.edu}
\affiliation{Department of Mathematics, University of California, Berkeley, California 94720, USA}
\author{Yunrui Qiu}
\thanks{Correspondence: yqiu8@nd.edu}
\affiliation{Department of Chemistry and Biochemistry, University of Notre Dame, Notre Dame, Indiana 46556, USA}

\author{Pinchen Xie}
\thanks{Correspondence: pinchenxie@lbl.gov}
\affiliation{Applied Mathematics and Computational Research Division, Lawrence Berkeley National Laboratory, Berkeley, CA 94720, USA}

\date{\today}

\begin{abstract}
Extracting collective variables (CVs) from atomistic ensembles is central to interpreting structural transitions and facilitating equilibrium sampling, yet realistic ensembles often exhibit imbalanced state populations and heterogeneous intrastate fluctuations. Using an analytically solvable two-state model, we prove that reconstruction-based methods, including principal component analysis (PCA) and autoencoders, lose state identity when intrastate structural fluctuations outweigh interstate structural variance. Counterintuitively, nonlinear decoding widens this failure regime. 
By contrast, neighborhood-preserving objectives exploit local structural proximity: a generalized uniform manifold approximation and projection (UMAP) objective favors state separation for any nonzero minority population. 
To learn CVs with this objective, we develop spectrally initialized parametric UMAP (SI-pUMAP) using nonparametric pretraining and unbiased Monte Carlo optimization. 
Across ferroelectric PbTiO$_3$ and the trp-cage and villin headpiece proteins, PCA and autoencoders mix states under imbalanced populations or large intrastate fluctuations, whereas kinetics-informed CVs merge structurally distinct but rapidly interconverting substates. Without kinetic information, SI-pUMAP resolves PbTiO$_3$ minority domains down to $0.1\%$ and protein substates below $5\%$ population, while capturing dominant slow conformational changes.
By clarifying the trade-off between global reconstruction and local neighborhood connectivity, these findings establish concrete criteria for selecting and designing CV-learning objectives in imbalanced atomistic ensembles.
\end{abstract}

\maketitle

Understanding structural transformations in solids and  conformational changes in biomolecules requires identifying collective rearrangements amid atomic fluctuations.
Collective variables (CVs) characterize these rearrangements by mapping atomic configurations to a low-dimensional space.
They help distinguish structural states and guide enhanced sampling of rare events~\cite{PredictingCrystalStructures2003,MolecularEnhancedSampling}.

Traditionally, CVs are selected using domain-specific heuristics, an approach that becomes difficult for complex systems.
Data-driven CV discovery from atomic configurations~\cite{EnhancedSamplingAge2026,UnderstandingRecentDeeplearning2023,UnifiedFrameworkMachine2023,CollectiveVariableDiscovery2022} offers an automated alternative, yet faces a major challenge: real datasets are rarely balanced.
Atomistic ensembles obtained from molecular dynamics (MD) modeling, deep generative models ~\cite{ScalableEmulationProtein2025,BioEmu22026}, and experiments~\cite{berman2000protein} often exhibit imbalanced state populations and heterogeneous intrastate fluctuations, arising from limited sampling, nonequilibrium protocols, or intrinsic features of the underlying energy landscape.
While existing methods optimize different learning objectives~\cite{EnhancedSamplingAge2026,UnderstandingRecentDeeplearning2023,UnifiedFrameworkMachine2023,CollectiveVariableDiscovery2022}, how those objectives behave in the imbalanced regime remains poorly understood.

A common strategy is to design learning objectives that exploit temporal correlations in the data. Representative methods build on variational treatments of Markov processes, including time-lagged independent component analysis (TICA), VAMPnet, and Deep-TICA~\cite{SlowDynamicsProtein2011, VAMPnetsDeepLearning2018, DeepLearningSlow2021, FlowMatchingOptimal2025}, or on information bottleneck principles, such as the state predictive information bottleneck, time-lagged autoencoders, and latent thermodynamic flows~\cite{StatePredictiveInformation2021, TimelaggedAutoencodersDeep2018, qiuLatentThermodynamicFlows2026}. While effective at capturing slow dynamics, these methods rely on temporally ordered trajectory data.

Beyond temporal correlations, prior knowledge of metastable basins or reference paths can guide CV discovery. The former underlies discriminant analysis methods~\cite{CollectiveVariablesLocal2018, DataDrivenCollectiveVariables2020}, as well as committor-based methods~\cite{ComputingCommittorFunctions2019},  while the latter enables path-based CVs~\cite{FreeEnergySpace2007}. 

However, unordered atomistic ensembles are becoming an increasingly important source of data for CV discovery, driven by recent advances in molecular structure prediction and ensemble emulation that enable efficient conformational sampling~\cite{jumperHighlyAccurateProtein2021a, waymentPredictingMultipleConformations2024, jingAlphaflow,zeniGenerativeModelInorganic2025, ScalableEmulationProtein2025, BioEmu22026} without structural priors. This motivates our focus on CV learning methods that operate directly on such atomistic ensembles.
Two common strategies in this setting are reconstruction-based methods, including principal component analysis (PCA)~\cite{EssentialDynamicsProteins1993}, autoencoders~\cite{MolecularEnhancedSampling}, and their generative variants~\cite{PredictiveCollectiveVariable2019}, and neighborhood-preserving manifold-learning methods, such as t-distributed stochastic neighbor embedding (t-SNE)~\cite{VisualizingDataUsing2008,MultiscaleReweightedStochastic2021} and uniform manifold approximation and projection (UMAP)~\cite{UMAPUniformManifold2020,UniformManifoldApproximation2024,ParametricUMAPEmbeddings2021a}.
The former seek an embedding that best reconstructs the high-dimensional configurations, whereas the latter aim to preserve local neighborhood structure.

Autoencoders are often the default choice for kinetic-free CV discovery~\cite{MolecularEnhancedSampling,UnifiedFrameworkMachine2023}, under the assumption that nonlinear expressivity overcomes the linear limitations of PCA.
Empirical studies, however, have reported better state separation with UMAP than with PCA in proteins~\cite{UMAPDimensionalityReduction2021,ProteinFoldingIntermediates2022} and solids~\cite{UnsupervisedIdentificationCrystal2025}, alongside autoencoder comparisons in non-atomistic~\cite{ParametricUMAPEmbeddings2021a} and colloidal~\cite{ComparingDimensionalityReduction2026} systems.
On the theoretical side, recent studies have developed a mathematical framework for analyzing autoencoder CVs through conditional variance minimization~\cite{UnderstandingRecentDeeplearning2023,AnalyzingMultimodalProbability2024}.
However, prior works have neither derived exact thresholds where reconstruction-based methods lose state identity, nor placed reconstruction and neighborhood-preserving objectives on a common analytical footing.
Here, we determine when optimal reconstruction fails in imbalanced atomistic ensembles, why nonlinear decoders can actually widen this failure regime, and how neighborhood preservation overcomes it.

We first address these questions analytically using a two-state toy model motivated by molecular torsional isomerization, with independently tunable state separation, population balance, and intrastate fluctuation amplitudes.
For one-dimensional (1D) embeddings of this model, we derive exact conditions under which every global reconstruction optimum of PCA and of a family of nonlinear autoencoders loses state identity---and show that greater nonlinear decoder expressivity actually widens this state-mixing regime.
In sharp contrast, a UMAP-based neighborhood-preserving objective favors state separation for any nonzero minority population in the large-sample limit.
Thus, while minimizing reconstruction loss can prioritize intrastate fluctuations over state separation, the UMAP-based objective avoids this failure even under severe sampling imbalance.
Such imbalances are common in both simulated and generative atomistic ensembles. In protein-folding studies, for example, parallel short MD trajectories often oversample certain states while rarely capturing others or the transitions between them~\cite{wanAdaptiveMarkovState2020}. Similarly, generative models may disproportionately sample dominant conformations.

To assess the implications of our theoretical findings for imbalanced atomistic ensembles, we implement spectrally initialized parametric UMAP (SI-pUMAP), a smooth realization of this UMAP-based objective that combines spectral initialization with unbiased Monte Carlo training.
We compare SI-pUMAP against PCA, nonlinear autoencoders, and Deep-TICA (for proteins only) on opposite ferroelectric domains in PbTiO$_3$ crystal and protein-folding trajectories of trp-cage and villin headpiece.
Across these benchmarks, PCA and autoencoders lose state resolution whenever intrastate fluctuations dominate global variance.
This occurs both under severe population imbalance (e.g., PbTiO$_3$ and trp-cage) and when disordered conformations fluctuate with much larger amplitude than folded ones, even in the minority (e.g., villin headpiece).
Meanwhile, Deep-TICA resolves the slowest global transitions but collapses native substates that interconvert on shorter time scales.
By contrast, SI-pUMAP distinguishes opposite PbTiO$_3$ domains even when one domain accounts for only $0.1\%$ of the training set, and resolves fine-grained protein substates occupying as little as $1.5\%$--$2.1\%$ of the conformational ensembles.
Moreover, despite relying solely on static structural neighborhoods, SI-pUMAP still retains substantial overlap with Deep-TICA's leading slowest kinetic modes, capturing both slow global transitions and faster local rearrangements.

Overall, reconstruction averages squared errors globally across all configurations, favoring state separation only when the associated contribution to global variance outweighs that of intrastate fluctuations.
Neighborhood-preserving objectives instead act through local $k$-nearest-neighbor connectivity and locally rescaled similarities: once configurations predominantly connect to neighbors within the same state, distinct basins repel one another in CV space without competing for global variance--even under severe population imbalance or nonuniform intrastate fluctuations.
This difference stems from the learning objective itself rather than the specific descriptors used to characterize an atomic configuration or the specific parameterization of the embedding mapping.
In practice, however, neighborhood preservation relies on sufficient local sampling and a physically meaningful distance metric.
By establishing these fundamental trade-offs, our work provides a principled basis for selecting and designing CV-learning objectives in imbalanced atomistic ensembles.

\section{Results}

\subsection{Analytical Comparison in a Two-State Toy Model}
\begin{figure}[t]
    \centering
    \includegraphics[width=\linewidth]{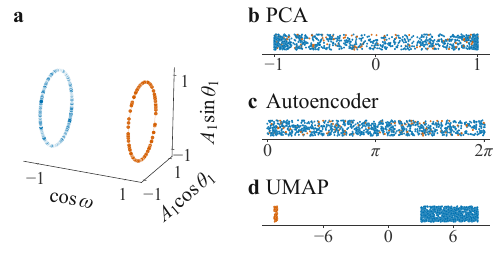}
    \caption{\textbf{State mixing under optimal reconstruction.}
    \textbf{a,} Two-state configuration ensemble ($m=1$, $A_1=1$, $\omega_0=0$) with minority fraction $p=0.1$.
    \textbf{b--d,} 1D embeddings from PCA (\textbf{b}), the nonlinear autoencoder (\textbf{c}), and the weighted cross-entropy objective (\textbf{d}), with vertical jitter added for visibility.}
    \label{toy_model}
\end{figure}

Torsional isomerization is a canonical example of state separation in biomolecules: rotation about a specific bond distinguishes conformational isomers, whereas other degrees of freedom fluctuate similarly across states.
Motivated by this setting, we define a two-state configuration ensemble with coordinates
\begin{equation}\label{toy-coordinates}
\begin{aligned}
\boldsymbol{\Gamma}=\bigl(&\cos\omega,\sin\omega,
A_1\cos\theta_1,A_1\sin\theta_1,\ldots,\\
&A_m\cos\theta_m,A_m\sin\theta_m\bigr)^{\top},
\end{aligned}
\end{equation}
where the state angle $\omega$ takes values $\omega_0$ and $\pi-\omega_0$ ($\omega_0\in[0,\pi/2)$) with probabilities $p\in[0,1/2]$ and $1-p$, idealizing two narrow basins, while $\theta_1,\ldots,\theta_m$ are independent uniform angles on $[0,2\pi)$ weighted by amplitudes $A_i>0$.
The ensemble can be schematically represented as two separated ``rings'' in configuration space (Fig.~\ref{toy_model}a) whose state separation, population balance, and intrastate fluctuation amplitudes can be tuned independently.

We compare 1D CVs constructed for $\boldsymbol{\Gamma}$ by PCA, a nonlinear autoencoder, and a UMAP-based objective.
In PCA, for the leading principal component, the interstate variance $V_{\mathrm{state}}=4p(1-p)\cos^2\omega_0$ competes against the largest single-mode fluctuation variance $V_{\mathrm{fluc}}=A_{\max}^2/2$, where $A_{\max}=\max_i A_i$.
Whenever strong sampling imbalance (small $p$), small state separation ($\omega_0$ near $\pi/2$), or large intrastate fluctuations yield $V_{\mathrm{state}}<V_{\mathrm{fluc}}$, the leading principal component aligns with a intrastate rotation and mixes the two states (Fig.~\ref{toy_model}b). The leading principal component separates the two states only when $V_{\mathrm{state}}>V_{\mathrm{fluc}}$.

Replacing linear PCA with a nonlinear autoencoder having a 1D periodic latent variable and a Fourier-basis decoder (see Methods for detailed definition) does not remedy this failure. The results are illustrated in Fig.~\ref{toy_model}c.
We prove in Methods that every global reconstruction minimizer of the autoencoder discards state identity over an even wider regime, $V_{\mathrm{state}}<2V_{\mathrm{fluc}}$, than that of PCA.
While a 1D principal component captures only half the variance of a circular mode ($V_{\mathrm{fluc}}=A_{\max}^2/2$), a nonlinear decoder can reconstruct the entire circle from a single latent angle ($2V_{\mathrm{fluc}}=A_{\max}^2$).
Thus, for $V_{\mathrm{fluc}}<V_{\mathrm{state}}<2V_{\mathrm{fluc}}$, PCA separates the states while optimal nonlinear reconstruction mixes them, showing that lower reconstruction error need not improve state resolution.

Finally, we consider a neighborhood-preserving objective generalizing UMAP~\cite{UMAPUniformManifold2020}.
Given $n$ sampled $\{\boldsymbol{\Gamma}_i\}_{i=1}^n$ in the configuration space, the pairwise similarity $b_{ij}\in[0,1]$ is calculated as a function of pairwise distance. $b_{ij}$ is nonzero only when $\boldsymbol{\Gamma}_j$ lies among the $k$ nearest neighbors of $\boldsymbol{\Gamma}_i$. Hence, $b_{ij}$ represents a sparse graph in the high-dimensional configuration space. Another pairwise similarity, $c_{ij}\in[0,1]$, is defined based on the pairwise distance in the low-dimensional embedding (CV) space and represents a complete, undirected graph.
The parameterizations of $b_{ij}$ and $c_{ij}$ are given in Methods.

The optimal embedding is obtained by aligning the neighborhood connectivity in configuration space with that in CV space through the maximization of a weighted cross-entropy objective:
\begin{equation}\label{WCE}
\begin{aligned}
    \mathcal{L}=\sum_{\substack{ i\neq j }}
\left[b_{ij}\ln c_{ij}+\gamma\;(1-b_{ij})\ln(1-c_{ij})\right].
\end{aligned}
\end{equation}
The first term pulls local neighbors together, while the second term scales the repulsive force that pushes non-neighbors apart by the factor $\gamma$. $\gamma=1$ recovers the standard UMAP objective~\cite{UMAPUniformManifold2020}.

For the configuration ensemble under consideration, the two states are separated by at least $2\cos\omega_0$ whereas same-state points can lie arbitrarily close. Therefore, for any fixed $p>0$ and $k$, a sufficiently large sample places each point's $k$ nearest neighbors strictly within its own state ($b_{ij}=0$ across states).
Cross-state pairs then interact only repulsively in \eqref{WCE}, so separating the two states in CV space strictly increases $\mathcal{L}$ (see Methods for proof). Figure~\ref{toy_model}d shows an example of such separation using a finite number of samples.

In summary, this toy model highlights a sharp contrast between the two classes of learning objectives. Reconstruction-based methods pit interstate variance against intrastate fluctuation, causing both PCA and the nonlinear autoencoder to discard state identity under sufficient sampling imbalance, with nonlinear decoding even widening the state-mixing regime. By contrast, because the objective \eqref{WCE} exploits connectivity locally through $k$ nearest neighbors, cross-state pairs interact repulsively once each state is locally well sampled, favoring state separation for arbitrarily small $p>0$ regardless of intrastate fluctuation amplitudes.
This minimal setting isolates how global reconstruction and local graph connectivity respond differently to the competition between state-defining displacements and abundant intrastate fluctuations, motivating our subsequent investigation of realistic solid-state and biomolecular systems.

\subsection{SI-pUMAP}\label{umap-cv-overview}
Applying the objective \eqref{WCE} to learn smooth CVs in realistic systems requires an explicit mapping, whereas the standard nonparametric UMAP optimizes only discrete coordinates of the embedded points~\cite{UMAPUniformManifold2020}. To provide such a mapping, we develop SI-pUMAP, a deep neural network (DNN) approach that learns smooth embeddings using \eqref{WCE} as the objective.
The standard parametric UMAP approach is not adopted here because it does not inherit UMAP's spectral initialization, which often critically influences the results~\cite{InitializationCriticalPreserving2021}.
Furthermore, the negative-sampling scheme of the standard parametric UMAP results in a biased approximation of \eqref{WCE}~\cite{UMAPsTrueLoss2021}, making the actual loss inconsistent with the analytical objective.
\begin{figure*}[t]
    \centering
    \includegraphics[width=\linewidth]{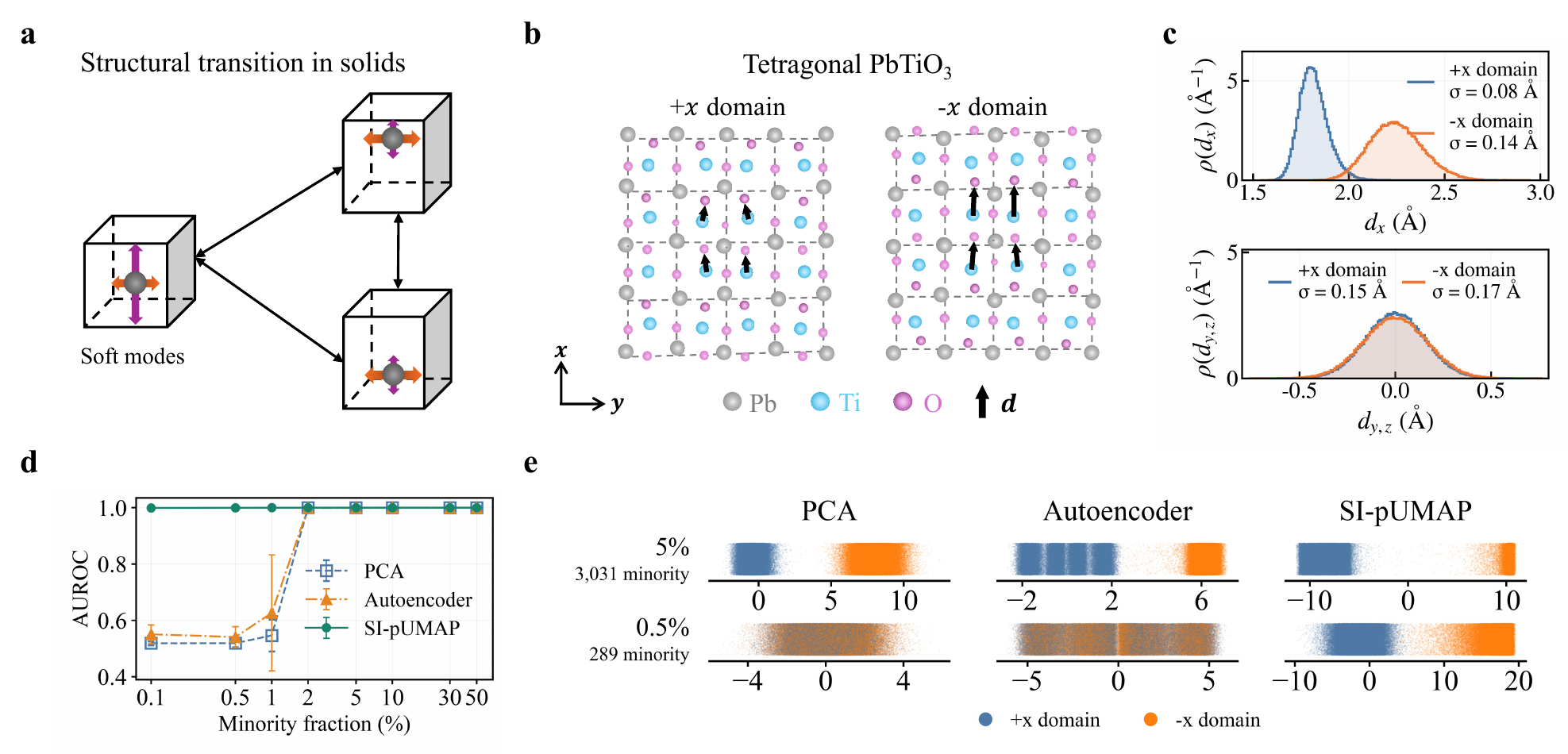}
    \caption{
\textbf{Resolving sparsely represented ferroelectric domains in PbTiO$_3$.}
\textbf{a,} Schematic of the competition between state-defining lattice distortions (purple) and orthogonal thermal fluctuations (orange) in solids.
\textbf{b,} $xy$-plane schematic of opposite polarization domains ($+x$ and $-x$) in tetragonal PbTiO$_3$, with lattice distortions exaggerated for visibility.
Black arrows mark the four Ti-to-O$_1$ displacement vectors $\mathbf{d}$ within one $2\times2$ layer. Concatenating all eight vectors of a $2\times2\times2$ block forms the 24-dimensional descriptor.
\textbf{c,} Probability densities $\rho$ of the longitudinal ($d_x$, top) and pooled transverse ($d_{y,z}$, bottom) descriptor components in the $+x$ (blue) and $-x$ (orange) domains; $\sigma$ denotes the within-domain standard deviation.
\textbf{d,} Test AUROC versus minority training fraction $p$ for PCA, the autoencoder, and SI-pUMAP. Markers and error bars indicate the mean and standard deviation across five independent runs on the balanced test set.
\textbf{e,} 1D CV embeddings from a representative run trained at $p=5\%$  and $p=0.5\%$, evaluated across all 144,342 local-environment samples with vertical jitter for visibility.
}
    \label{solid_summary}
\end{figure*}
SI-pUMAP overcomes these limitations by incorporating spectral initialization and unbiased Monte Carlo sampling of \eqref{WCE} in the training process.
For a given configuration ensemble $X=\left\{\boldsymbol{x}_i\right\}_{i=1}^{n}$, we first construct smooth descriptors $\boldsymbol{y}_i=g(\boldsymbol{x}_i)$ that are invariant or equivariant to the symmetries of the system. A smooth DNN $f_{\boldsymbol{\Phi}}$ maps these descriptors to the CV space, giving $\boldsymbol{z}_i=f_{\boldsymbol{\Phi}}(\boldsymbol{y}_i)$. The DNN is pretrained by minimizing the mean squared error relative to the spectrally initialized nonparametric UMAP coordinates $\boldsymbol{z}_i^{\text{SI}}$, and then refined by maximizing the score in \eqref{WCE} using unbiased Monte Carlo estimates. Details of the training are given in Methods.

\subsection{Identifying Ferroelectric Domains}

In an anharmonic crystal, resolving structural order requires separating coherent lattice distortions that define a phase or domain~\cite{cochran1960crystal,cowley1980structural} from thermal fluctuations within it (Fig.~\ref{solid_summary}a). Their contribution to the global variance of an ensemble can become comparable whenever a domain is sparsely populated, such as during incipient domain nucleation. We examine this regime using local atomic environments from opposite ferroelectric domains of tetragonal PbTiO$_3$ crystal, a prototypical perovskite in which collective cation--anion off-centering coexists with pronounced thermal disorder~\cite{xie2025prb}.

Configuration ensembles for the $+x$ and $-x$ polarized domains of PbTiO$_3$ are drawn from NPT-MD trajectories of a $9\times9\times9$ supercell at 700~K (99 saved frames per domain), simulated within the Deep Potential framework~\cite{DeepPotentialMD2018} using the density-functional-theory-trained potential of Ref.~\citenum{xie2025prb}. Because 700~K is below, but not far from, the tetragonal-cubic phase transition point, the thermal lattice fluctuations are substantial, yet the tetragonal polarization remains stable. This permits two symmetry-equivalent ensembles for a controlled test of domain resolution under sampling imbalance.

Within each Ti-centered perovskite cell (Fig.~\ref{solid_summary}b), we track the relative Cartesian vector $\mathbf{d}$ from Ti to its positive-$x$ oxygen neighbor O$_1$ under periodic boundary conditions, using a fixed Ti--O$_1$ assignment across both domains. Each Ti site in a configuration sample anchors a local $2\times2\times2$ block of unit cells, leading to 72,171 local-environment samples per domain. Concatenating the eight $\mathbf{d}$ vectors within each block in a fixed order defines a 24-dimensional descriptor per sample. Fig.~\ref{solid_summary}b shows four such vectors in one layer of a block. Crucially, we retain the eight individual bond vectors rather than averaging them over the block: while spatial averaging would suppress thermal noise by hand, keeping unaveraged local coordinates tests whether a CV-learning objective can isolate collective polar order without sacrificing spatial resolution.

The descriptor distributions in Fig.~\ref{solid_summary}c make the competing scales explicit. Along the polarization axis, $d_x$ separates the short Ti--O$_1$ bond of the $+x$ domain (mean $1.82$~\AA) from the elongated bond of the $-x$ domain ($2.25$~\AA). Perpendicular to the polarization axis, however, the transverse components $d_y$ and $d_z$ fluctuate around zero with overlapping distributions whose standard deviations ($0.15$--$0.17$~\AA) exceed the within-domain longitudinal fluctuations ($0.08$ and $0.14$~\AA). Thus, while polar off-centering dominates the variance of a balanced ensemble, the thermal transverse fluctuations carry comparable single-bond fluctuations across twice as many coordinates, setting up a challenging case for CV identification once one domain becomes rare.

Using identical descriptors and an $8:1:1$ split of the configuration ensembles into training, validation, and test sets, we learn 1D CVs with PCA, a nonlinear autoencoder, and SI-pUMAP. To introduce controlled sampling imbalance, we retain all 57,591 $+x$ training samples as the majority domain and randomly subsample $-x$ training samples across five random seeds so that the minority fraction $p$, defined as the proportion of $-x$ samples in the combined training set, varies from 50\% (balanced) down to 0.1\%. Meanwhile, the validation and test sets are kept balanced.
Here, SI-pUMAP uses $k=10$ nearest neighbors and maps the 24-dimensional descriptor to a 1D CV using a DNN with three hidden layers of widths $1024$--$256$--$64$. The autoencoder uses a 1D bottleneck and symmetric encoder--decoder networks, with encoder hidden-layer widths selected between $256$--$32$ and $1024$--$256$--$64$ according to the validation reconstruction error. Both methods use $\tanh$ activations in their hidden layers.

We quantify domain resolution on the balanced test set using the area under the receiver operating characteristic curve (AUROC), which measures separability of the $+x$ and $-x$ distributions along the 1D CV ($1$ indicating non-overlapping separation and $0.5$ indicating complete mixing). Down to a minority fraction of $p=2\%$, all three methods cleanly separate the two domains, achieving mean test AUROC values above $0.999$ (Fig.~\ref{solid_summary}d). Below this threshold, however, reconstruction-based CVs abruptly fail: at $p=1\%$, the autoencoder exhibits large run-to-run instability, and by $p=0.1\%$ both PCA and the autoencoder approach complete state mixing, whereas SI-pUMAP maintains nearly perfect separation. In Fig.~\ref{solid_summary}e, embeddings of all 144,342 environments from a representative run illustrate this breakdown: at $p=5\%$ all three CVs resolve the two domains, whereas at $p=0.5\%$ PCA and the autoencoder collapse them into a single overlapping distribution while SI-pUMAP preserves a clean gap.

Inspection of the learned representations confirms that this breakdown follows the mechanism predicted by our two-state toy model. Because the inter-domain variance scales as $p(1-p)$ while thermal fluctuations within the majority $+x$ domain remain fixed, decreasing $p$ eventually tips the global variance balance from polar off-centering to transverse thermal motion. Nonlinear decoding in the autoencoder does not prevent this switch, demonstrating that neural-network expressivity cannot rescue a reconstruction objective once majority-state fluctuations dominate the loss. By contrast, even at $p=0.5\%$ and $0.1\%$, the minority domain is distinguished by SI-pUMAP.

This benchmark highlights an important practical lesson for solid-state simulations. During domain switching, or within complex polar textures such as vortices and skyrmions~\cite{ObservationPolarVortices2016,ObservationPolarSkyrmions2019}, minority domains and interfacial motifs may occupy only a small fraction of unit cells and cannot be isolated by bulk spatial averaging. In such settings, reconstruction-driven CVs risk overlooking rare structural motifs in favor of bulk thermal fluctuation, whereas neighborhood-preserving CVs can resolve sparse local order directly from unaveraged atomic displacements.

\begin{figure}[t]
    \centering
    \includegraphics[width=\linewidth]{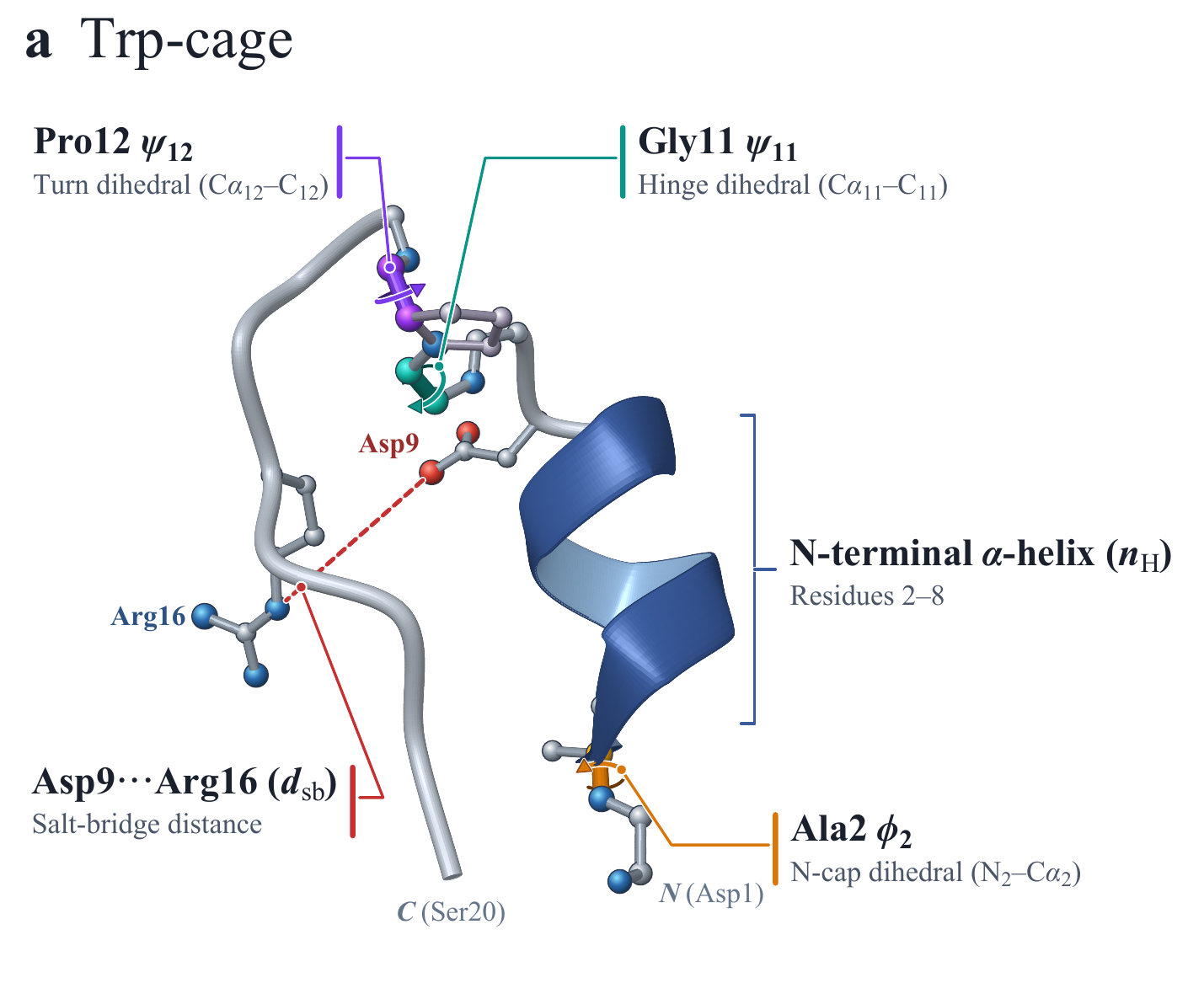}\\[1em]
    \includegraphics[width=\linewidth]{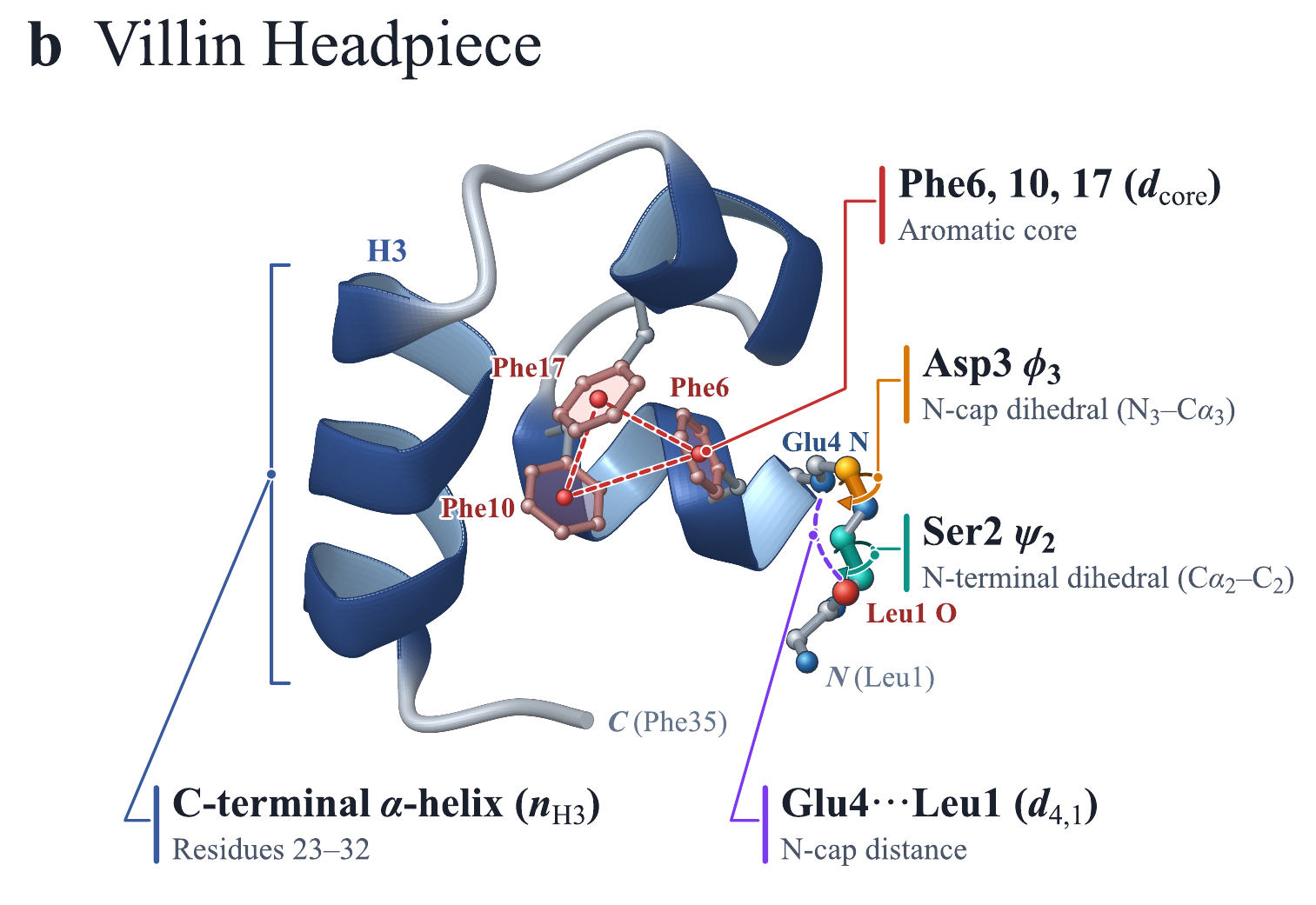}
    \caption{\textbf{Folded reference structures and structural observables.}
    Structural observables used to define conformational states of \textbf{a,} trp-cage (Table~\ref{tab:trpcage-states}) and \textbf{b,} villin headpiece (Table~\ref{tab:villin-states}).}
    \label{protein_observables}
\end{figure}

\subsection{Identifying Protein Conformational States}
Whereas the PbTiO$_3$ benchmark examines two symmetry-related domains under controlled subsampling, protein-folding trajectories present a naturally imbalanced multistate ensemble spanning native, partially folded and unfolded conformations, with large fluctuations in the unfolded ensemble potentially dominating global variance.
To evaluate CV learning in this setting, we analyze long MD trajectories of two small proteins, the $20$-residue K8A mutant of trp-cage and the $35$-residue villin headpiece subdomain~\cite{SubmicrosecondProteinFolding2006}, hereafter referred to as trp-cage and villin headpiece, respectively.
Their folded reference structures are shown in Fig.~\ref{protein_observables}. Because long MD trajectories also provide temporal correlation, we compare SI-pUMAP against both reconstruction-based methods (PCA and nonlinear autoencoder) and kinetic-based Deep-TICA. The autoencoder and Deep-TICA are implemented using \texttt{mlcolvar}~\cite{UnifiedFrameworkMachine2023}.
For all methods, protein conformations are represented by the sines and cosines of dihedral angles of non-terminal amino acid residues, consistent with the periodic coordinate representation of our toy model in \eqref{toy-coordinates}. Hyperparameters for DNN training are provided in the Supplemental Material.

\begin{figure*}[t]
    \centering
    \includegraphics[width=\linewidth]{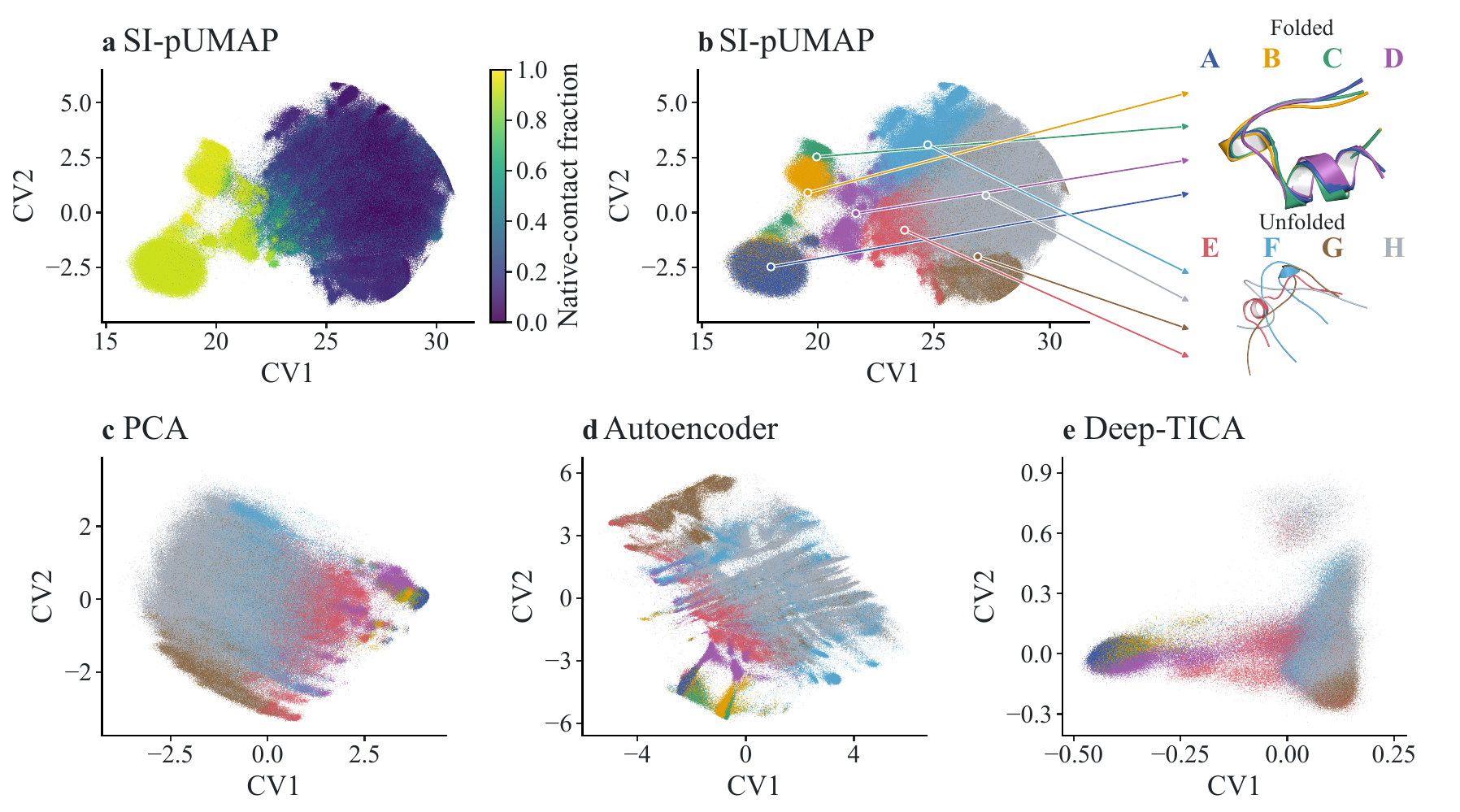}
    \caption{\textbf{Resolving fine-grained conformational substates of trp-cage.}
    \textbf{a,} SI-pUMAP embedding colored by the smooth fraction of native contacts relative to the reference folded structure.
    \textbf{b,} Same embedding colored by the eight states defined in Table~\ref{tab:trpcage-states}, with representative conformations for folded (A--D) and unfolded (E--H) states shown on the right.
    \textbf{c--e,} Embeddings from PCA (\textbf{c}), the autoencoder (\textbf{d}), and Deep-TICA (\textbf{e}), colored by the same state assignments as in \textbf{b}.}
    \label{trp_summary_new}
\end{figure*}

\begin{table*}[t]
    \centering
    \caption{\textbf{State assignments for trp-cage.} States A--H defined by the five observables in Fig.~\ref{protein_observables}a (dihedrals wrapped to $[-180^\circ,180^\circ)$; full definitions in the SM).  }
    \label{tab:trpcage-states}
    \setlength{\tabcolsep}{1.1em}
    \begin{tabular}{c l r}
    \toprule
    \textbf{State} & \textbf{Assignment criteria} & \textbf{Frame percentage (\%)} \\
    \midrule
    \rowcolor{black!6}
    A & $n_{\mathrm{H}}=7$,
        $\psi_{12}\in[-75^\circ,45^\circ)$,
        $\psi_{11}\in[-90^\circ,30^\circ)$
      & 7.57 \\
    B & $3\le n_{\mathrm{H}}\le 6$,
        $\psi_{12}\in[-75^\circ,45^\circ)$,
        $\psi_{11}\in[-90^\circ,30^\circ)$,
        $\phi_{2}\in[-125^\circ,5^\circ)$
      & 4.77 \\
    \rowcolor{black!6}
    C & $3\le n_{\mathrm{H}}\le 6$,
        $\psi_{12}\in[-75^\circ,45^\circ)$,
        $\psi_{11}\in[-90^\circ,30^\circ)$,
        $\phi_{2}\notin[-125^\circ,5^\circ)$
      & 1.52 \\
    D & $n_{\mathrm{H}}\ge 3$,
        $\psi_{12}\in[-75^\circ,45^\circ)$,
        $\psi_{11}\notin[-90^\circ,30^\circ)$
      & 4.57 \\
    \rowcolor{black!6}
    E & $n_{\mathrm{H}}\ge 3$,
        $\psi_{12}\notin[-75^\circ,45^\circ)$
      & 6.87 \\
    F & $n_{\mathrm{H}}<3$,
        $\psi_{12}\in[-75^\circ,45^\circ)$
      & 14.57 \\
    \rowcolor{black!6}
    G & $n_{\mathrm{H}}<3$,
        $\psi_{12}\notin[-75^\circ,45^\circ)$,
        $d_{\mathrm{sb}}\le 4$\,\AA
      & 9.15 \\
    H & $n_{\mathrm{H}}<3$,
        $\psi_{12}\notin[-75^\circ,45^\circ)$,
        $d_{\mathrm{sb}}>4$\,\AA
      & 50.99 \\
    \bottomrule
    \end{tabular}
\end{table*}

\textbf{Trp-cage}. We first analyze a $208$-$\mu$s MD trajectory of trp-cage ($\sim 10^6$ frames recorded every $0.2$~ns) from D.~E.~Shaw Research~\cite{HowFastFoldingProteins2011}. MD was performed at $290$~K using the CHARMM22* force field~\cite{HowRobustAre2011} and a modified TIP3P water model.
SI-pUMAP maps the $72$-dimensional dihedral feature space to two-dimensional (2D) CV space using a three-hidden-layer ($256$--$128$--$64$) DNN with $\tanh$ activations.
Colored by the smooth native-contact fraction relative to the folded reference conformation, the SI-pUMAP embedding (Fig.~\ref{trp_summary_new}a) cleanly separates folded, high-native-contact conformations on the left from a broad unfolded basin on the right.

To benchmark conformational resolution against biologically meaningful states, we partition the configuration space into eight states (see Table~\ref{tab:trpcage-states}) using five structural observables known to govern trp-cage folding~\cite{TrpcageOptimizingStability2008}, marked on the folded reference structure in Fig.~\ref{protein_observables}a:
the N-terminal $\alpha$-helix residue count $n_{\mathrm{H}}$, the N-cap dihedral Ala2~$\phi_2$, the central hinge dihedral Gly11~$\psi_{11}$, the turn dihedral Pro12~$\psi_{12}$, and the minimum Asp9$\cdots$Arg16 salt-bridge distance $d_{\mathrm{sb}}$. These observables exhibit generally weak pairwise Pearson correlations (Supplemental Material, Table~\ref{tab:trpcage_descriptor_correlations}).

Every threshold in Table~\ref{tab:trpcage-states} sits at a density minimum or natural gap of its marginal distribution rather than an arbitrary cutoff (Supplemental Material, Fig.~\ref{trpcage_histograms}).
Specifically, $\phi_2$, $\psi_{11}$, and $\psi_{12}$ separate canonical and alternative torsional basins, $n_{\mathrm{H}}$ distinguishes non-helical ($<3$), frayed ($3$--$6$), and intact ($7$) helices, and $d_{\mathrm{sb}}=4$\,\AA\ marks salt-bridge closure.
Enumerating all $3\times 2^4=48$ combinations of these cutoffs would splinter the configuration ensemble into physically uninformative cells.
We therefore combine them conditionally: $n_{\mathrm{H}}$ first separates helical conformations (States~A--E, $n_{\mathrm{H}}\ge 3$) from non-helical ones (States~F--H, $n_{\mathrm{H}}<3$).
Within the helical group, $\psi_{12}$, $\psi_{11}$, and $\phi_2$ resolve the folded and partially helical substates, while $\psi_{12}$ and $d_{\mathrm{sb}}$ partition the non-helical states.
Other coordinates such as Trp6--proline packing could resolve finer detail, but these eight states provide a compact reference set for comparing CV methods.

Notably, without supplying $n_{\mathrm{H}}$ or $d_{\mathrm{sb}}$ in the 72-dimensional dihedral input, SI-pUMAP separates all eight states into spatially distinct regions arranged by progressive loss of native structure (Fig.~\ref{trp_summary_new}b).
The four folded substates A--D ($18.42\%$ of frames combined) form well-separated clusters on the left: the intact native helix (State~A, $7.57\%$), the two frayed helical substates split by Ala2~$\phi_2$ (State~B, $4.77\%$, and sparse State~C, $1.52\%$), and the Gly11-flipped helical state (State~D, $4.56\%$).
Across the transition region, partially helical State~E ($6.87\%$, extended Pro12~$\psi_{12}$) bridges State~D into the disordered ensemble ($n_{\mathrm{H}}<3$), within which SI-pUMAP separates Pro12-canonical State~F ($14.56\%$) and distinguishes salt-bridge-intact conformations (State~G, $9.15\%$) from the dominant unconstrained coil state (State~H, $50.99\%$).

Constructing 2D CVs from the same inputs with PCA, the autoencoder, and Deep-TICA reveals distinct mechanisms of state mixing (Fig.~\ref{trp_summary_new}c--e).
Because unfolded conformations (States~E--H) constitute $81.57\%$ of all frames and undergo large-amplitude backbone rotations, PCA (Fig.~\ref{trp_summary_new}c) devotes nearly its entire 2D plane to spreading out unfolded coils (dominated by State~H) while compressing all four folded substates A--D into a small lobe on the far right.
In the autoencoder (Fig.~\ref{trp_summary_new}d), State~D and salt-bridge-stabilized State~G partially separate, yet most of the CV space is still consumed by striated, overlapping unfolded states (E, F, and H), while folded substates A, B, and C remain tightly superposed at the bottom, consistent with our analytical result that reconstruction prioritizes high-variance majority-state fluctuations over minority-state separation.
Deep-TICA (Fig.~\ref{trp_summary_new}e) captures the global folding--unfolding transition along its first coordinate and isolates a small kinetically slow unfolded cluster along its second, but collapses folded substates A--D on the left and merges F--H on the right because local substate interconversions (such as N-terminal fraying or loop flips) relax faster than global folding. 

Trp-cage thus illustrates the objective-level trade-offs when folded conformations ($18.4\%$) coexist with an abundant, high-variance unfolded ensemble ($81.6\%$).
Both PCA and the nonlinear autoencoder spend most of the CV space reconstructing unfolded coil motions, leaving minority folded substates compressed or superposed.
Since Deep-TICA learns decorrelated components associated with distinct relaxation modes, its 2D CV space prioritizes the slowest processes at the expense of resolving faster local transitions, such as helix fraying.
By requiring only local neighborhood connectivity within each basin, SI-pUMAP avoids both limitations and resolves conformational substates down to $1.5\%$ of the trajectory.
Notably, despite using no kinetic information, the first SI-pUMAP coordinate correlates strongly with the slowest Deep-TICA mode ($r=0.863$), and the second correlates moderately with Deep-TICA second and third modes (Supplemental Material, Fig.~\ref{trpcage_pearson}), demonstrating that equilibrium neighborhood structure retains slow dynamics information while resolving fine-grained conformational substates.

\begin{figure*}[t]
    \centering
    \includegraphics[width=\linewidth]{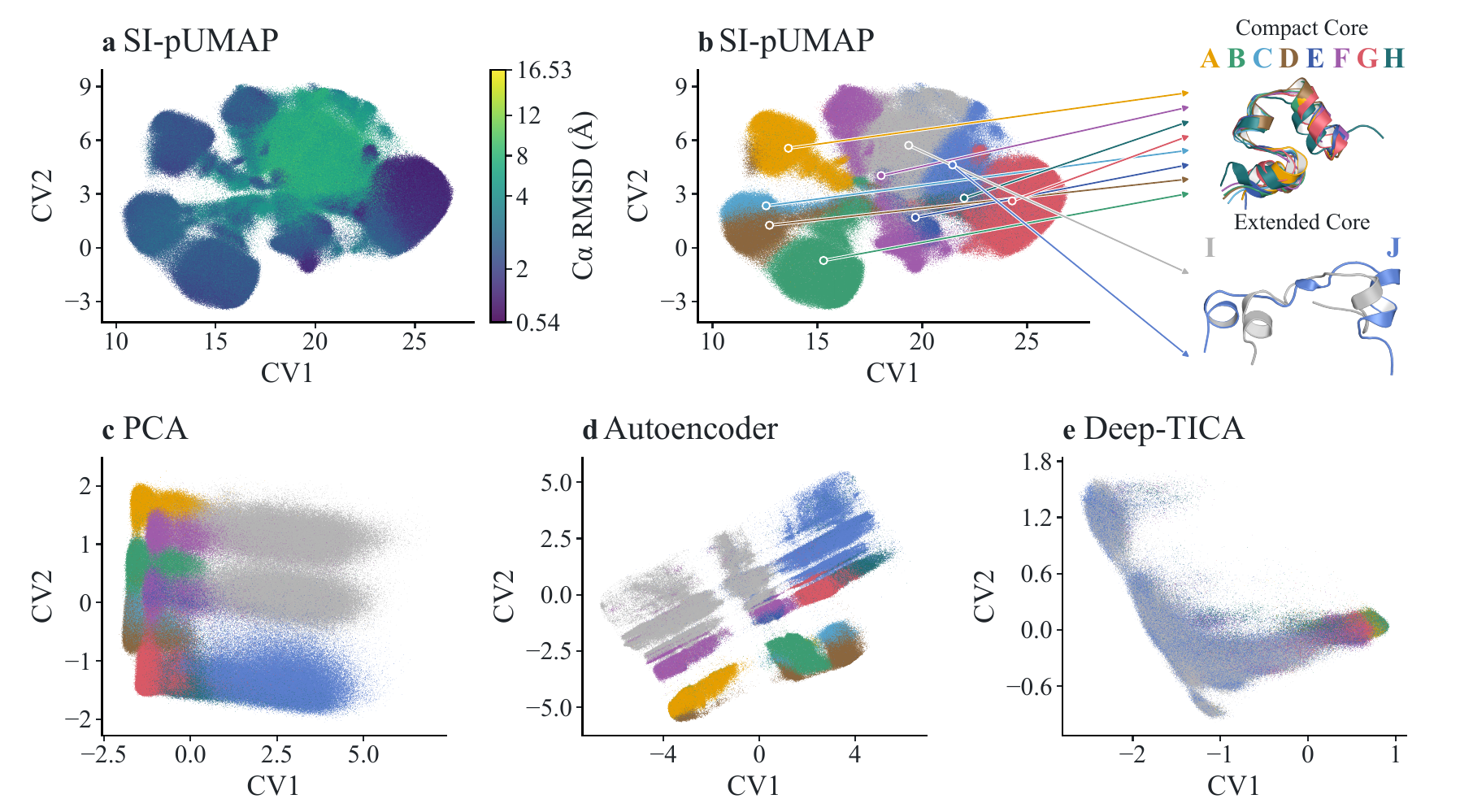}
    \caption{\textbf{Resolving fine-grained conformational substates of villin headpiece.}
    \textbf{a,} SI-pUMAP embedding colored by the C$_\alpha$ RMSD relative to the folded reference structure.
    \textbf{b,} Same embedding colored by the ten states defined in Table~\ref{tab:villin-states}, with representative conformations for compact-core (A--H) and extended-core (I, J) states shown on the right.
    \textbf{c--e,} Embeddings from PCA (\textbf{c}), the autoencoder (\textbf{d}), and Deep-TICA (\textbf{e}), colored by the same state assignments as in \textbf{b}.}
    \label{villin_summary_new}
\end{figure*}

\begin{table*}[t]
    \centering
    \caption{\textbf{State assignments for villin headpiece.} States A--J defined by the five observables in Fig.~\ref{protein_observables}b (dihedrals wrapped to $[-180^\circ,180^\circ)$; full definitions in the SM).}
    \label{tab:villin-states}
    \setlength{\tabcolsep}{1.1em}
    \begin{tabular}{c l r}
    \toprule
    \textbf{State} & \textbf{Assignment criteria} & \textbf{Frame percentage (\%)} \\
    \midrule
    \rowcolor{black!6}
    A & $d_{\mathrm{core}}<8.50$\,\AA,
        $d_{4,1}<4.50$\,\AA,
        $\phi_3\in[0^\circ,130^\circ)$,
        $\psi_2\in[-120^\circ,90^\circ)$
      & 8.50 \\
    B & $d_{\mathrm{core}}<8.50$\,\AA,
        $d_{4,1}\geq4.50$\,\AA,
        $\phi_3\in[0^\circ,130^\circ)$,
        $\psi_2\in[-120^\circ,90^\circ)$
      & 13.76 \\
    \rowcolor{black!6}
    C & $d_{\mathrm{core}}<8.50$\,\AA,
        $d_{4,1}<4.50$\,\AA,
        $\phi_3\in[0^\circ,130^\circ)$,
        $\psi_2\notin[-120^\circ,90^\circ)$
      & 2.86 \\
    D & $d_{\mathrm{core}}<8.50$\,\AA,
        $d_{4,1}\geq4.50$\,\AA,
        $\phi_3\in[0^\circ,130^\circ)$,
        $\psi_2\notin[-120^\circ,90^\circ)$
      & 5.83 \\
    \rowcolor{black!6}
    E & $d_{\mathrm{core}}<8.50$\,\AA,
        $d_{4,1}<4.50$\,\AA,
        $\phi_3\notin[0^\circ,130^\circ)$,
        $\psi_2\in[-120^\circ,90^\circ)$
      & 2.09 \\
    F & $d_{\mathrm{core}}<8.50$\,\AA,
        $d_{4,1}\geq4.50$\,\AA,
        $\phi_3\notin[0^\circ,130^\circ)$,
        $\psi_2\in[-120^\circ,90^\circ)$
      & 11.98 \\
    \rowcolor{black!6}
    G & $d_{\mathrm{core}}<8.50$\,\AA,
        $n_{\mathrm{H3}}\geq8$,
        $\phi_3\notin[0^\circ,130^\circ)$,
        $\psi_2\notin[-120^\circ,90^\circ)$
      & 20.44 \\
    H & $d_{\mathrm{core}}<8.50$\,\AA,
        $n_{\mathrm{H3}}<8$,
        $\phi_3\notin[0^\circ,130^\circ)$,
        $\psi_2\notin[-120^\circ,90^\circ)$
      & 2.81 \\
    \rowcolor{black!6}
    I & $d_{\mathrm{core}}\geq8.50$\,\AA,
        $\psi_2\in[-120^\circ,90^\circ)$
      & 20.94 \\
    J & $d_{\mathrm{core}}\geq8.50$\,\AA,
        $\psi_2\notin[-120^\circ,90^\circ)$
      & 10.80 \\
    \bottomrule
    \end{tabular}
\end{table*}

\textbf{Villin Headpiece}. We further analyze a $305$-$\mu$s MD trajectory of villin headpiece ($\sim 1.5\times 10^6$ frames recorded every $0.2$~ns) from D.~E.~Shaw Research~\cite{ProteinFoldingKinetics2012}. MD was performed at $360$~K using the Amber ff99SB*-ILDN force field~\cite{SystematicValidationProtein2012} and TIP3P water model.
SI-pUMAP maps the $124$-dimensional dihedral feature space to 2D CV space via a three-hidden-layer ($256$--$128$--$64$) $\tanh$ DNN.
Colored by the C$_\alpha$ root-mean-square deviation (RMSD) from the folded crystal structure~\cite{SubmicrosecondProteinFolding2006,pdb2F4K}, the SI-pUMAP embedding (Fig.~\ref{villin_summary_new}a) resolves multiple low-RMSD native basins surrounding an upper-central basin of higher-RMSD conformations.

We partition the trajectory into ten states (A--J; Table~\ref{tab:villin-states}) using five structural observables, marked on the folded reference structure~\cite{SubmicrosecondProteinFolding2006} in Fig.~\ref{protein_observables}b:
the maximum pairwise distance $d_{\mathrm{core}}$ among the aromatic ring centroids of Phe6, Phe10, and Phe17; the C-terminal $\alpha$-helix residue count $n_{\mathrm{H3}}$ (residues 23--32); the N-terminal dihedrals Ser2~$\psi_2$ and Asp3~$\phi_3$; and the Glu4~N$\cdots$Leu1~O distance $d_{4,1}$.
Pairwise Pearson correlations are weak across all pairs except between $d_{\mathrm{core}}$ and $n_{\mathrm{H3}}$, reflecting coupled loss of C-terminal helicity as the hydrophobic core opens (Supplemental Material, Table~\ref{tab:villin_descriptor_correlations}).
Each threshold in Table~\ref{tab:villin-states} sits at a density minimum of its marginal distribution (Supplemental Material, Fig.~\ref{villin_histograms}).
Following the same hierarchical strategy rather than taking all $2^5=32$ binary products, we reserve fine-grained N-cap and fraying subdivisions for the compact-core ensemble and coarse-grain the disordered extended-core ensemble.
At the top level, $d_{\mathrm{core}}=8.50$\,\AA\ separates compact-core (States~A--H, $68.27\%$) from extended-core (States~I--J, $31.73\%$) conformations.
Within the compact core, $d_{4,1}$ splits three $(\phi_3,\psi_2)$ N-cap sectors into closed and open pairs (States~A--F), while $n_{\mathrm{H3}}$ splits the remaining sector into intact native State~G and C-terminally frayed State~H.
In the extended-core ensemble, we retain only the $\psi_2$ split into States~I and J rather than subdividing disordered conformations by every local N-cap and helical cutoff.

SI-pUMAP organizes the compact- and extended-core ensembles into well-resolved peripheral basins surrounding a central region (Fig.~\ref{villin_summary_new}b).
Within the compact core, States~A, B, E, and native State~G form distinct peripheral lobes, States~C and D partition a shared left-hand lobe, and frayed State~H ($2.81\%$) sits along the inner boundary between State~G and the extended-core basin.
Within the extended-core basin, SI-pUMAP distinguishes States~I and J by $\psi_2$, corresponding to more compact versus more extended backbone geometry around Ser2.
In addition, State~F and State~I can be further split into two lobes separated by Ser2~$\phi_2$, which is part of the 124-dimensional dihedral input though omitted from Table~\ref{tab:villin-states} to keep the reference table compact.
Overall, SI-pUMAP separates compact- from extended-core conformations and resolves compact-core substates down to $2.1\%$ of the trajectory (State~E), while also capturing torsional substructure finer than the ten reference states.

Constructing 2D CVs from the same inputs with PCA, the autoencoder, and Deep-TICA reveals distinct trade-offs (Fig.~\ref{villin_summary_new}c--e).
Extended-core conformations here form a minority at $31.73\%$ of frames, compared with $81.57\%$ unfolded conformations in trp-cage.
Even so, their unconstrained coil rotations generate much larger variance than motions within folded helices.
Consequently, PCA devotes most of its plane to spreading out extended-core States~I and J, while compressing compact-core substates A--H into narrow, overlapping bands on the left (Fig.~\ref{villin_summary_new}c).
The autoencoder separates several compact-core groups more clearly than PCA, yet extended-core states still occupy over half of the latent space in striated bands (Fig.~\ref{villin_summary_new}d).
Several compact-core substates also remain superposed: State~D overlaps States~A and B, and States~E--H are compressed along a narrow stripe.
Large intrastate fluctuation can thus dominate reconstruction even when the disordered state is in the minority.
Notably, both PCA and the autoencoder split State~I into two subclusters, a distinction likewise preserved within State~I by SI-pUMAP and visible upon further resolving Ser2~$\phi_2$.
By contrast, Deep-TICA at a $180$~ns lag time mainly captures global core opening along its first coordinate (Fig.~\ref{villin_summary_new}e).
This leaves States~I and J superposed, while collapsing all eight compact-core substates because local N-cap and fraying transitions equilibrate faster than global folding.

The case study of villin headpiece complements trp-cage by isolating the effect of intrastate fluctuation amplitude when disordered conformations are in the minority ($31.7\%$).
Large coil motions still dominate global reconstruction error, causing PCA and the nonlinear autoencoder to crowd compact-core substates.
Meanwhile, Deep-TICA isolates core opening but collapses faster rearrangements.
Because SI-pUMAP relies on local neighborhood connectivity within each basin, it is more robust against unfolded fluctuations and resolves native substates down to $2.1\%$ of the trajectory.
Mode-correlation analysis further shows that SI-pUMAP encodes villin headpiece's slow core opening nonlinearly (moderate linear correlation with Deep-TICA~1, $r=0.499$) while capturing faster local rearrangements reflected in higher-order modes (up to $r=0.690$ with Deep-TICA~7; Supplemental Material, Fig.~\ref{villin_pearson}).

\section{Discussion}
Severe population imbalances and heterogeneous intrastate fluctuations are very common in atomistic simulations, arising from limited sampling and the intrinsic heterogeneity of the underlying landscape.
In this regime, our theoretical and numerical results show that reconstruction-based CV learning fails whenever intrastate fluctuations outweigh state-defining displacements in global variance.
This breakdown occurs both when a state is rarely sampled (PbTiO$_3$ and trp-cage) and when disordered conformations fluctuate much more strongly than ordered ones, even in the minority (villin headpiece).
Crucially, contrary to a common assumption in practice, replacing linear PCA with an expressive nonlinear autoencoder does not cure this bias.
Because a nonlinear decoder can reconstruct multi-coordinate intrastate motions from a single latent variable, lowering reconstruction error can actually widen the regime in which state identity is lost.
Instead, by aligning neighborhood connectivity in configuration and CV space, SI-pUMAP decouples state separation from global variance while providing a smooth, differentiable CV.

Shifting from global reconstruction to neighborhood preservation changes both how states are resolved and what limits resolution in practice.
In a global reconstruction objective, a rare state is downweighted by its small population fraction while a broad, disordered state is amplified by its large coordinate variance, so either imbalance can bury ordered basins beneath intrastate fluctuations.
In a neighborhood-preserving objective such as SI-pUMAP, by contrast, each configuration is pulled only toward its $k$ closest structural neighbors with similarities rescaled to local density, while non-neighbors repel.
Consequently, a compact, sparsely populated basin and a diffuse, strongly fluctuating basin can each remain internally cohesive yet mutually repulsive: large intrastate fluctuations need not be reproduced metrically across the embedding, and a rare basin never has to outvote the majority's global variance---it only needs enough samples to keep its local neighborhood graph connected.
In PbTiO$_3$, this local sample efficiency allows SI-pUMAP to resolve the minority domain from fewer than $60$ training samples at $p=0.1\%$.
Such sensitivity to sparsely visited basins is well suited for iterative enhanced sampling~\cite{ChasingCollectiveVariables2021}, where brief excursions into a new state can be resolved upon retraining long before populations equilibrate.
At the same time, deploying SI-pUMAP in active biasing simulations will require validating stability across sparsely sampled transition regions, an important step beyond the static ensembles analyzed here.

Neighborhood preservation also depends on the chosen input features and distance metrics that represent the structural changes of interest.
In the extended-core ensemble of villin headpiece, for instance, large N-terminal torsional fluctuations may mask other structural motifs, such as C-terminal helicity.
Combining neighborhood-preserving CVs with adaptive input features or chemically weighted distance metrics may mitigate this sensitivity.

\section{Methods}\label{method}
\subsection{Analytical Results for Two-State Toy Model}\label{two-state-proofs}
All expectations below are relative to the probability distribution of the random vector \eqref{toy-coordinates}.
Let $F=\sum_{j=1}^m A_j^2$, so the total configurational variance is $V_{\mathrm{state}}+F$.
For reconstruction-based methods, we minimize the mean squared reconstruction error $\mathcal E(E,D)=\mathbb E\lVert\boldsymbol{\Gamma}-D\circ E(\boldsymbol{\Gamma})\rVert^2$ over specified encoder and decoder families.

\textit{Linear Reconstruction.}
Let $E_1(\bm \Gamma)=\bm{a}^{\top}\bm{\Gamma}+\alpha$, where $\bm{a}\in\mathbb{R}^{2m+2}$ and $\alpha\in\mathbb{R}$, and $D_1(z)=\bm{b}z+\bm{\beta}$, where $\bm{b},\,\bm{\beta}\in\mathbb{R}^{2m+2}$.
We prove that
\begin{equation*}
    \mathcal E(E_1,D_1)\geq V_{\mathrm{state}}+F-\max\{V_{\mathrm{state}},V_{\mathrm{fluc}}\},
\end{equation*}
where equality holds if and only if $\bm{a}$ is the leading eigenvector of the covariance matrix of $\bm{\Gamma}$, as in PCA. Independence makes the covariance matrix diagonal, with entries $V_{\mathrm{state}},0,A_1^2/2,A_1^2/2,\cdots,A_m^2/2,A_m^2/2$.
Consequently, when $V_{\mathrm{state}}<V_{\mathrm{fluc}}$, the minimizer mixes the states. A detailed derivation is provided in the Supplemental Material.

\textit{Nonlinear Reconstruction.}
The nonlinear family used in \textit{Results} has a periodic encoder and a real-valued Fourier-basis decoder, namely $E_2(\bm{\Gamma})=k_0\omega+\sum_{i=1}^mk_i\theta_i\;(\text{mod}\; 2\pi)$, where $\bm{k}=(k_0,k_1,\cdots,k_m)\in\mathbb{Z}^{m+1}$, and $D_2(z)=\sum_{k=-L}^L\bm{d}_k\exp(ikz)$, where $L$ is a positive integer, $\bm{d}_k\in\mathbb{C}^{2m+2}$ for $(-L\leq k\leq L)$, and $\bm{d}_k=\overline{\bm{d}_{-k}}$. We prove that
\begin{equation*}
    \mathcal E(E_2,D_2)\geq V_{\mathrm{state}}+F-\max\{V_{\mathrm{state}},A_{\max}^2\}.
\end{equation*}
When $V_{\mathrm{state}}<A_{\max}^2$, every minimizer encodes a single fluctuation angle $\theta_{i^*}$ with $A_{i^*}=A_{\max}$, up to a sign and a state-independent shift. When $V_{\mathrm{state}}>A_{\max}^2$, every minimizer encodes only $\omega$ and therefore separates the states. A detailed derivation is provided in the Supplemental Material.

\textit{Weighted Cross-Entropy Objective.}
Let $\mathcal I_s$ denote the index set of state $s\in\{1,2\}$.
When $b_{ij}=0$ for all interstate pairs, we have $\mathcal L=\mathcal L_{\mathrm{within}}+\mathcal L_{\mathrm{between}}$, where
\begin{equation*}\label{WCE_toy}
\begin{aligned}
\mathcal L_{\mathrm{within}}
&=\sum_{s=1}^{2}\sum_{i\neq j\in\mathcal I_s}\left[b_{ij}\ln c_{ij}+\gamma(1-b_{ij})\ln(1-c_{ij})\right],\\
\mathcal L_{\mathrm{between}}
&=2\gamma\sum_{i\in\mathcal I_1}\sum_{j\in\mathcal I_2}
\ln(1-c_{ij}).
\end{aligned}
\end{equation*}
A rigid translation of either state's embedding preserves $\mathcal L_{\mathrm{within}}$, while increasing the interstate distance strictly raises $\mathcal L_{\mathrm{between}}$, which converges to zero as the interstate distance tends to infinity.

\subsection{Implementation of SI-pUMAP}
\textit{Graph Representation.}
Following UMAP~\cite{UMAPUniformManifold2020}, we construct undirected weighted graphs for \(Y=\{\bm{y}_i\}_{i=1}^n\) and its low-dimensional representation, \(Z=\{\bm{z}_i\}_{i=1}^n\), respectively.
For each \(\boldsymbol{y}_i\), we identify its $k$ nearest neighbors and denote them by \(Y_i=\{\boldsymbol{y}_{i_j}\}_{j=1}^k\).
Define $w_{ii_j}=\exp\!\left(-\max\{0,\lVert\boldsymbol{y}_i-\boldsymbol{y}_{i_j}\rVert-\rho_i\}/\sigma_i\right)$ for $1\le i\le n,\;1\le j\le k$ and $w_{ij}=0$ otherwise.
Here, $\lVert\cdot\rVert$ denotes the Euclidean norm, \(\rho_i=\min\{\lVert\boldsymbol{y}_i-\boldsymbol{y}_{i_j}\rVert:1\le j\le k,\;\lVert\boldsymbol{y}_i-\boldsymbol{y}_{i_j}\rVert>0\}\), and \(\sigma_i\) is obtained numerically by solving \(\sum_{j=1}^{k}\exp\bigl(-\max\{0,\lVert\boldsymbol{y}_i-\boldsymbol{y}_{i_j}\rVert-\rho_i\}/\sigma_i\bigr)=\log_2 k\). Let $b_{ij}=w_{ij}+w_{ji}-w_{ij}w_{ji}$.
Then, we define $c_{ij}(\boldsymbol{\Phi})=\bigl[1+a\lVert f_{\boldsymbol{\Phi}}(\boldsymbol{y}_i)-f_{\boldsymbol{\Phi}}(\boldsymbol{y}_j)\rVert^{2b}\bigr]^{-1}$ for $1\leq i,j\leq n$, where \(a\) and \(b\) are numerically determined by least-squares fitting of the nonsmooth target function that equals \(1\) when \(\lVert\boldsymbol{y}_i-\boldsymbol{y}_j\rVert\le d_{m}\), and equals \(\exp(-\lVert\boldsymbol{y}_i-\boldsymbol{y}_j\rVert+d_{m})\) otherwise.
$d_{m}$ is a hyperparameter controlling the crowding level of the embedding.
Since the adjacency matrix \(C=(c_{ij}(\boldsymbol{\Phi}))_{1\le i,j\le n}\) is dense, we avoid explicitly constructing and storing $C$ by evaluating its entries on demand.

\textit{Spectral Initialization.} For spectral initialization, we apply spectrally initialized UMAP to \(Y\) and use the resulting coordinates \(\{\boldsymbol{z}_i^{\text{SI}}\}_{i=1}^n\) as pretraining targets:
\begin{equation}\label{MSE-SI}
    \mathcal{L}_{\text{MSE}}(\boldsymbol{\Phi})=\frac{1}{n}\sum_{i=1}^n\lVert\boldsymbol{z}_i^{\text{SI}}-f_{\boldsymbol{\Phi}}(\bm{y}_i)\rVert^2.
\end{equation}

\textit{Monte Carlo Estimation of Eq.~\eqref{WCE}.}
Define $\mathcal{E}=\{(i,j):b_{ij}>0\}$, $S=\sum_{(i,j)\in\mathcal{E}}b_{ij}$, and $W=\sum_{i\neq j}(1-b_{ij})=n(n-1)-S$. We independently draw \(N_{1}\) pairs \(\{(I_r,J_r):1\le r\le N_{1}\}\) from \(\mathcal{E}\) according to \(p_{ij}=b_{ij}/S,\;(i,j)\in\mathcal{E}\) and \(N_2\) pairs \(\{(U_{s},V_{s}):1\leq s\leq N_2\}\) from $\{(i,j):1\leq i\neq j\leq n\}$ according to \(q_{ij}=(1-b_{ij})/W,\;1\leq i\neq j\leq n\), with replacement.
The sample counts $N_{1,2}$ are hyperparameters affecting precision and computational cost. Each repulsive pair $(U_{s},V_{s})$ is sampled by first choosing an anchor $U_s=i$ with probability $R_i/W$, where $R_i=\sum_{j\ne i}(1-b_{ij})=(n-1)-\sum_{j\ne i}b_{ij}$, and then repeatedly proposing an endpoint $j\ne i$ uniformly and accepting it with probability $1-b_{ij}$ until one is accepted.  For $R_i>0$, a single trial accepts $j\ne i$ with probability $(1-b_{ij})/(n-1)$ and accepts some endpoint with total probability $R_i/(n-1)>0$, so the first accepted endpoint satisfies $\mathbb{P}(V_s=j\mid U_s=i)=(1-b_{ij})/R_i$ and thus $\mathbb{P}(U_s=i,V_s=j)=(R_i/W)(1-b_{ij})/R_i=(1-b_{ij})/W=q_{ij}$. If $R_i=0$, then $1-b_{ij}=0$ for all $j\ne i$, so $\mathbb{P}(U_s=i,V_s=j)=0=q_{ij}$. Hence this procedure samples $\{q_{ij}\}_{1\leq i\neq j\leq n}$ exactly. 
During training, we evaluate the following loss and update $\bm\Phi$ accordingly:
\begin{equation}\label{batch-loss}
\begin{aligned}
\widehat{\mathcal L}(\boldsymbol{\Phi})
&=-
\frac{S}{n(n-1)N_1}\sum_{r=1}^{N_1}\ln c_{I_rJ_r}(\boldsymbol{\Phi})\\&-
\frac{\gamma W}{n(n-1)N_2}\sum_{s=1}^{N_2}\ln\bigl(1-c_{U_{s}V_{s}}(\boldsymbol{\Phi})\bigr).
\end{aligned}
\end{equation}
Taking the expectation of \eqref{batch-loss} yields $\mathbb{E}[\widehat{\mathcal L}(\boldsymbol{\Phi})]= -\mathcal{L}/[n(n-1)]$.

\textit{Workflow.} The DNN is first pretrained according to \eqref{MSE-SI} and then refined by minimizing \eqref{batch-loss}.
Smooth descriptors and $\tanh$ activations make $f_{\boldsymbol{\Phi}}\circ g$ differentiable with respect to atomic coordinates, as required for biasing forces.
System-specific DNN architectures and hyperparameters are reported in \textit{Results} and the Supplemental Material.

\section{Data Availability}
The molecular dynamics trajectories of trp-cage~\cite{HowFastFoldingProteins2011} and villin headpiece~\cite{ProteinFoldingKinetics2012} were obtained from D.~E.~Shaw Research and are available from D.~E.~Shaw Research upon request. The tetragonal PbTiO$_3$ trajectories were generated using the Deep Potential model of Ref.~\citenum{xie2025prb}. Curated datasets supporting the findings of this study will be made publicly available on Zenodo. The SI-pUMAP implementation and analysis scripts for reproducing the theoretical examples and atomistic benchmarks are publicly available on GitHub at \url{https://github.com/yuntao2022/SI-pUMAP}~\cite{Lu2026SIPUMAP}.

\section{Acknowledgments}
We thank Wentao Lyu for fruitful discussions. Pinchen Xie is supported by the Luis W. Alvarez Fellowship and the DOE Advanced Scientific Computing Research (ASCR) Applied Mathematics program under Contract No.~DE-AC02-05CH11231. Yunrui Qiu acknowledges support from startup funds
provided by the University of Notre Dame. This research used the Lawrencium computational cluster resource provided by the IT Division at the Lawrence Berkeley National Laboratory (supported by the Director, Office of Science, Office of Basic Energy Sciences, of the U.S.~Department of Energy under Contract No.~DE-AC02-05CH11231). The authors thank D. E. Shaw Research for making their simulation data available.

\bibliography{BIB}

\onecolumngrid
\clearpage

\setcounter{section}{0}
\setcounter{secnumdepth}{3}
\renewcommand*{\thesection}{\arabic{section}}
\renewcommand*{\thesubsection}{\thesection.\arabic{subsection}}
\renewcommand*{\thesubsubsection}{\thesubsection.\arabic{subsubsection}}

\setcounter{figure}{0}
\setcounter{table}{0}
\setcounter{equation}{0}
\renewcommand*{\thefigure}{S\arabic{figure}}
\renewcommand*{\thetable}{S\arabic{table}}
\renewcommand*{\theequation}{S\arabic{equation}}

\def\theHsection{SM.\arabic{section}}
\def\theHsubsection{\theHsection.\arabic{subsection}}
\def\theHsubsubsection{\theHsubsection.\arabic{subsubsection}}
\def\theHfigure{SM.\arabic{figure}}
\def\theHtable{SM.\arabic{table}}
\def\theHequation{SM.\arabic{equation}}

\pdfbookmark[0]{Supplemental Material}{supplemental-material}
\begin{center}
    {\large\bfseries Supplemental Material for\par}
    \smallskip
    {\large\bfseries \ManuscriptTitle\par}
    \medskip
    Yuntao Lu\textsuperscript{1},
    Yunrui Qiu\textsuperscript{2}, and
    Pinchen Xie\textsuperscript{3}\par
    \smallskip
    {\small
    \textsuperscript{1}\,Department of Mathematics, University of California,
    Berkeley, California 94720, USA\\
    \textsuperscript{2}\,Department of Chemistry and Biochemistry, University of Notre Dame,
    Notre Dame, Indiana 46556, USA\\
    \textsuperscript{3}\,Applied Mathematics and Computational Research Division,
    Lawrence Berkeley National Laboratory, Berkeley, CA 94720, USA\par}
    \medskip
    (Dated: \today)
\end{center}

\supplementalcontents
\clearpage
\section{Proofs of Analytical Results for the Two-State Toy Model}
In this section, we derive the global minimizers for two families of autoencoders introduced in the main text.

\subsection{Linear Autoencoder (PCA)}
At the global minimum of the mean squared reconstruction loss, the linear autoencoder with a 1D latent space yields the same embedding as the first principal component given by PCA up to nonzero scaling and translation.
The coefficients of the encoder $E_1(\bm{\Gamma})$ and the decoder $D_1(z)$ discussed in the main text are optimized by minimizing the following mean squared reconstruction loss:
\begin{equation}\label{loss_linear}
\mathcal E(E_1,D_1)=\mathbb{E}[\|\bm{\Gamma}-D_1\circ E_1(\bm{\Gamma})\|^2].
\end{equation}
Assume $\bm{b}\neq\bm{0}$. By \eqref{loss_linear}, we have
\[
\begin{aligned}
\mathcal E(E_1,D_1)
&=\mathbb{E}\!\left[\|\bm{\Gamma}
-\bm{b}(\bm{a}^{\top}\bm{\Gamma}+\alpha)-\bm{\beta}\|^2\right]\\
&=\mathbb E[\|\bm\Gamma\|^2] -2\mathbb E[(\bm b^\top\bm\Gamma)(\bm a^\top\bm\Gamma)] +\|\bm b\|^2\mathbb E[(\bm a^\top\bm\Gamma)^2] -2(\bm b\alpha+\bm\beta)^\top (\bm{I}-\bm b\bm a^\top)\mathbb E[\bm\Gamma] +\|\bm b\alpha+\bm\beta\|^2\\
&=\mathbb E[\|\bm\Gamma\|^2] -2\bm b^\top\operatorname{Cov}(\bm\Gamma)\bm a -2(\bm b^\top\mathbb E[\bm\Gamma])(\bm a^\top\mathbb E[\bm\Gamma])+\|\bm b\|^2\bm a^\top\operatorname{Cov}(\bm\Gamma)\bm a
+\|\bm b\|^2(\bm a^\top\mathbb E[\bm\Gamma])^2\\
&\quad-2(\bm b\alpha+\bm\beta)^\top (\bm{I}-\bm b\bm a^\top)\mathbb E[\bm\Gamma] +\|\bm b\alpha+\bm\beta\|^2\\
&=\mathbb{E}[\|\bm{\Gamma}\|^2]-\|\mathbb{E}[\bm{\Gamma}]\|^2
-2\bm{b}^{\top}\operatorname{Cov}(\bm{\Gamma})\bm{a}
+\|\bm{b}\|^2\bm{a}^{\top}\operatorname{Cov}(\bm{\Gamma})\bm{a}
+\|(\bm I-\bm{b}\bm{a}^{\top})\mathbb{E}[\bm{\Gamma}]
-\bm{b}\alpha-\bm{\beta}\|^2\\
&=4p(1-p)\cos^2\omega_0+\sum_{i=1}^{m}A_i^2 -\frac{\bm b^\top\operatorname{Cov}(\bm\Gamma)\bm b}{\|\bm b\|^2} +\|\bm b\|^2 \left(\bm a-\frac{\bm b}{\|\bm b\|^2}\right)^\top \operatorname{Cov}(\bm\Gamma) \left(\bm a-\frac{\bm b}{\|\bm b\|^2}\right)\\ &\quad+\|(\bm I-\bm b\bm a^\top)\mathbb E[\bm\Gamma] -\bm b\alpha-\bm\beta\|^2\\ &\geq4p(1-p)\cos^2\omega_0+\sum_{i=1}^{m}A_i^2 -\max\left\{4p(1-p)\cos^2\omega_0,\max_{1\leq i\leq m}\frac{A_i^2}{2}\right\},
\end{aligned}
\]
where $\bm{I}$ denotes the identity matrix and the covariance matrix is given by
\begin{equation*}
\begin{aligned}
    \operatorname{Cov}(\bm{\Gamma})&=\mathbb{E}[\bm \Gamma\bm \Gamma^\top]- \mathbb{E}[\bm \Gamma]\mathbb{E}[\bm \Gamma^\top]=\operatorname{diag}\{4p(1-p)\cos^2\omega_0,0,A_1^2/2,A_1^2/2,\cdots,A_m^2/2,A_m^2/2\}.
\end{aligned}
\end{equation*}
Since $\operatorname{Cov}(\bm{\Gamma})$ is positive semidefinite, we have
$\left(\bm a-\bm b/\|\bm b\|^2\right)^\top \operatorname{Cov}(\bm\Gamma) \left(\bm a-\bm b/\|\bm b\|^2\right)\geq 0$.
Moreover, by the variational principle, $\bm b^\top\operatorname{Cov}(\bm\Gamma)\bm b/\|\bm b\|^2$ is bounded above by the largest eigenvalue of $\operatorname{Cov}(\bm\Gamma)$.
The minimum is obtained when \(\bm b\) is a nonzero leading eigenvector, $\bm a=\bm b/\|\bm b\|^2$, $\alpha=-\bm a^\top\mathbb E[\bm\Gamma]$, and $\bm\beta=\mathbb E[\bm\Gamma]$. For \(\bm b=0\), the loss is $4p(1-p)\cos^2\omega_0+\sum_{i=1}^{m}A_i^2
+\|\mathbb E[\bm\Gamma]-\bm\beta\|^2\geq 4p(1-p)\cos^2\omega_0+\sum_{i=1}^{m}A_i^2$.

In conclusion, an optimal encoder projects $\bm{\Gamma}$ onto a leading direction of $\operatorname{Cov}(\bm{\Gamma})$, up to nonzero scaling and an additive constant, almost surely.
When $4p(1-p)\cos^2\omega_0<\max_{1\leq i\leq m}\{A_i^2\}/2$, the leading eigenspace is spanned by the fluctuation directions associated with the angles $\theta_i$ for which $A_i$ attains its maximum. The encoder is therefore independent of $\omega$.
When $4p(1-p)\cos^2\omega_0>\max_{1\leq i\leq m}\{A_i^2\}/2$, one optimal centered encoder is $E_1(\bm{\Gamma})=\cos\omega-(2p-1)\cos\omega_0$, which identifies the two states.
At equality, both state-separating and state-independent optimal encoders exist.
In particular, if $\max_{1\leq i\leq m}\{A_i\}>\sqrt{2}\cos\omega_0$, the encoder cannot identify the two states for any admissible $p$.

\subsection{Fourier-Basis Nonlinear Autoencoder}
We adopt the following mean squared reconstruction loss for the periodic encoder $E_2(\bm{\Gamma})$ and Fourier-basis decoder $D_2(z)$:
\begin{equation}\label{loss_fourier}
\mathcal E(E_2,D_2)=\mathbb{E}[\|\bm{\Gamma}-D_2\circ E_2(\bm{\Gamma})\|^2].
\end{equation}

For a given integer $\ell$, by the independence of random variables, we have
\begin{equation*}
\begin{aligned}
    \mathbb{E}[\mathrm{e}^{i\ell E_2(\bm{\Gamma})}]&= \mathbb E[\mathrm{e}^{i\ell k_0\omega}] \prod_{j=1}^m \mathbb E[\mathrm{e}^{i\ell k_j\theta_j}]= \left[p\mathrm{e}^{i\ell k_0\omega_0}+(1-p)(-1)^{\ell k_0}\mathrm{e}^{-i\ell k_0\omega_0}\right] \prod_{j=1}^m \bm 1_{\{\ell k_j=0\}},
\end{aligned}
\end{equation*}
where $\bm 1_{\Lambda}$ denotes the indicator function over a set $\Lambda$.
Therefore, if $k_i\neq 0$ for some $1\leq i\leq m$, $\mathbb{E}[\mathrm{e}^{i\ell E_2(\bm{\Gamma})}]$ is nonzero if and only if $\ell=0$.

\textbf{Case 1}: $k_i\neq 0$ for some $1\leq i\leq m$.
\begin{equation}\label{loss_case1}
\begin{aligned}
\mathcal E(E_2,D_2)=&\mathbb{E}\|\bm{\Gamma}\|^2
-\sum_{k=-L}^{L}
\left(
\bm{d}_k^*
\mathbb{E}\!\left[
\bm{\Gamma}\mathrm{e}^{-ikE_2(\bm{\Gamma})}
\right]
+
\mathbb{E}\!\left[
\bm{\Gamma}\mathrm{e}^{-ikE_2(\bm{\Gamma})}
\right]^*
\bm{d}_k
\right)+\sum_{k=-L}^L\|\bm{d}_k\|^2\\=&
\mathbb{E}\|\bm{\Gamma}\|^2+\sum_{k=-L}^L\|\bm{d}_k-\mathbb{E}[\bm{\Gamma}\mathrm{e}^{-ikE_2(\bm{\Gamma})}]\|^2 -\sum_{k=-L}^L\|\mathbb{E}[\bm{\Gamma}\mathrm{e}^{-ikE_2(\bm{\Gamma})}]\|^2.
\end{aligned}
\end{equation}
Given the encoder, \eqref{loss_case1} is minimized by choosing $\bm{d}_k=\mathbb{E}[\bm{\Gamma}\mathrm{e}^{-ikE_2(\bm{\Gamma})}]$ for $-L\leq k\leq L$. Note that $\bm{d}_k=\overline{\bm{d}_{-k}}$ is automatically satisfied.
Therefore, it remains to maximize $\sum_{k=-L}^L\|\mathbb{E}[\bm{\Gamma}\mathrm{e}^{-ikE_2(\bm{\Gamma})}]\|^2$.
Using the independence of the random variables, we obtain
\begin{equation*}
\begin{aligned}
\mathbb E[\cos\omega\,\mathrm e^{-ikE_2(\bm{\Gamma})}] &=\mathbb E[\cos\omega\,\mathrm e^{-ikk_0\omega}] \,\prod_{j=1}^m\mathbb E[\mathrm e^{-ikk_j\theta_j}]\\
&=\cos\omega_0\left[p\mathrm e^{-ikk_0\omega_0}-(1-p)(-1)^{kk_0}\mathrm e^{ikk_0\omega_0}\right] \prod_{j=1}^m\bm1_{\{kk_j=0\}},\\ \mathbb E[\sin\omega\,\mathrm e^{-ikE_2(\bm{\Gamma})}]&=\sin\omega_0\left[p\mathrm e^{-ikk_0\omega_0}+(1-p)(-1)^{kk_0}\mathrm e^{ikk_0\omega_0}\right] \prod_{j=1}^m\bm1_{\{kk_j=0\}},\\
\mathbb E[A_i\cos\theta_i\,\mathrm e^{-ikE_2(\bm{\Gamma})}] &=A_i\mathbb E[\mathrm e^{-ikk_0\omega}] \,\mathbb E[\cos\theta_i\,\mathrm e^{-ikk_i\theta_i}] \prod_{\substack{1\le j\le m\\j\ne i}}\mathbb E[\mathrm e^{-ikk_j\theta_j}]\\&
=\frac{A_i}{2} \left[p\mathrm e^{-ikk_0\omega_0}+(1-p)(-1)^{kk_0}\mathrm e^{ikk_0\omega_0}\right]
\left(\bm1_{\{kk_i=1\}}+\bm1_{\{kk_i=-1\}}\right) \prod_{\substack{1\le j\le m\\j\ne i}}\bm1_{\{kk_j=0\}},
\\ \mathbb E[A_i\sin\theta_i\,\mathrm e^{-ikE_2(\bm{\Gamma})}] &=A_i\mathbb E[\mathrm e^{-ikk_0\omega}] \,\mathbb E[\sin\theta_i\,\mathrm e^{-ikk_i\theta_i}] \prod_{j\ne i}\mathbb E[\mathrm e^{-ikk_j\theta_j}]\\&
=\frac{A_i}{2i} \left[p\mathrm e^{-ikk_0\omega_0}+(1-p)(-1)^{kk_0}\mathrm e^{ikk_0\omega_0}\right]
\left(\bm1_{\{kk_i=1\}}-\bm1_{\{kk_i=-1\}}\right) \prod_{\substack{1\le j\le m\\j\ne i}}\bm1_{\{kk_j=0\}}.
\end{aligned}
\end{equation*}

\textbf{Case 1.1}: $k_i=\pm1$ and $k_j=0\;(j\ne i,\ 1\le j\le m)$ hold for some $1\leq i\leq m$.
\begin{equation}\label{case1.1}
\begin{aligned}
\sum_{k=-L}^L\|\mathbb{E}[\bm{\Gamma}\mathrm{e}^{-ikE_2(\bm{\Gamma})}]\|^2&=\sum_{k=-1}^1\|\mathbb{E}[\bm{\Gamma}\mathrm{e}^{-ikE_2(\bm{\Gamma})}]\|^2
\\&=(2p-1)^2\cos^2\omega_0+\sin^2\omega_0+A_i^2\left|p\mathrm e^{-ik_0\omega_0}+(1-p)(-1)^{k_0}\mathrm e^{ik_0\omega_0}\right|^2.
\end{aligned}
\end{equation}

\textbf{Case 1.2}: At least one of $k_i\;(1\leq i\leq m)$ is nonzero, but there does not exist $i$ such that $k_i=\pm1,\;k_j=0\;(j\ne i,\ 1\le j\le m)$.
\begin{equation}\label{case1.2}
\begin{aligned}
\sum_{k=-L}^L\|\mathbb{E}[\bm{\Gamma}\mathrm{e}^{-ikE_2(\bm{\Gamma})}]\|^2=(2p-1)^2\cos^2\omega_0+\sin^2\omega_0.
\end{aligned}
\end{equation}

Comparing \eqref{case1.1} and \eqref{case1.2}, the minimum of \eqref{loss_case1} in \textbf{Case 1} is
\begin{equation}\label{loss_1}
\begin{aligned}
\min_{\text{Case 1}} \mathcal E(E_2,D_2)=\sum_{i=1}^m A_i^2+4p(1-p)\cos^2\omega_0-\max_{1\leq i\leq m}A_i^2.
\end{aligned}
\end{equation}
This minimum is attained by choosing $k_0$ such that $k_0(\pi-2\omega_0)\in2\pi\mathbb{Z}$, $k_{i^*}=\pm1$ for some $i^*\in \arg\max_i A_i$, and $k_j=0\;(j\ne i^*,\ 1\le j\le m)$.

\textbf{Case 2}: $k_i=0$ for all $1\leq i\leq m$. We have $E_2(\bm{\Gamma})=k_0\omega\;(\text{mod}\;2\pi)$.
Let $P$ denote the orthogonal projection onto the first two coordinates. Since $\mathbb E[(I-P)\bm{\Gamma}\mid\omega]=0$, we have
\[
\mathcal E(E_2,D_2)=\mathcal E(E_2,P\circ D_2)
+\mathbb E\!\left[\|(I-P)D_2(k_0\omega)\|^2\right].
\]
The projected decoder $P\circ D_2$ belongs to the same Fourier family, with coefficients $P\bm d_k$. Thus, in minimizing the loss in this case, we may assume $D_2=P\circ D_2$. We then have
\begin{equation}\label{loss_case2}
\begin{aligned}
\mathcal E(E_2,D_2)=&\sum_{i=1}^m A_i^2+\mathbb E\left[
\|\cos\omega\,\bm e_0+\sin\omega\,\bm e_1-D_2(k_0\omega)\|^2
\right]\\=&\sum_{i=1}^m A_i^2+p\|\cos\omega_0\,\bm e_0+\sin\omega_0\,\bm e_1-D_2(k_0\omega_0)\|^2\\&+(1-p)\|-\cos\omega_0\,\bm e_0+\sin\omega_0\,\bm e_1-D_2(k_0(\pi-\omega_0))\|^2,
\end{aligned}
\end{equation}
where $\bm{e}_0,\bm{e}_1\in\mathbb{R}^{2m+2}$ denote the vectors whose first and second entries, respectively, are one and whose remaining entries are zero.

\textbf{Case 2.1}: $k_i=0$ for all $1\leq i\leq m$ and $k_0(\pi-2\omega_0)\in2\pi\mathbb{Z}$. In this case, \eqref{loss_case2} reduces to
\begin{equation*}
\begin{aligned}
\mathcal E(E_2,D_2)
&=\sum_{i=1}^m A_i^2
+p\left\|\cos\omega_0\,\bm e_0+\sin\omega_0\,\bm e_1-D_2(k_0\omega_0)\right\|^2\\
&\quad +(1-p)\left\|-\cos\omega_0\,\bm e_0+\sin\omega_0\,\bm e_1-D_2(k_0\omega_0)\right\|^2\\
&=\sum_{i=1}^m A_i^2+1+\left\|D_2(k_0\omega_0)\right\|^2
-2\left[(2p-1)\cos\omega_0\,\bm e_0+\sin\omega_0\,\bm e_1\right]^\top D_2(k_0\omega_0)\\
&=\sum_{i=1}^m A_i^2+4p(1-p)\cos^2\omega_0
+\left\|D_2(k_0\omega_0)-(2p-1)\cos\omega_0\,\bm e_0-\sin\omega_0\,\bm e_1\right\|^2.
\end{aligned}
\end{equation*}
Therefore,
\begin{equation}\label{loss_2.1}
\min_{\text{Case 2.1}} \mathcal E(E_2,D_2)
=\sum_{i=1}^m A_i^2+4p(1-p)\cos^2\omega_0,
\end{equation}
with equality if and only if $D_2(k_0\omega_0)=\sum_{k=-L}^{L}\bm d_k\mathrm e^{ikk_0\omega_0}
=(2p-1)\cos\omega_0\,\bm{e}_0+\sin\omega_0\,\bm{e}_1$.

\textbf{Case 2.2}: $k_i=0$ for all $1\leq i\leq m$ and $k_0(\pi-2\omega_0)\notin2\pi\mathbb{Z}$. In this case, \eqref{loss_case2} reduces to
\begin{equation}\label{loss_2.2}
\begin{aligned}
\mathcal E(E_2,D_2)
=&\sum_{i=1}^m A_i^2
+p\left\|\cos\omega_0\,\bm e_0+\sin\omega_0\,\bm e_1-D_2(k_0\omega_0)\right\|^2
\\&+(1-p)\left\|-\cos\omega_0\,\bm e_0+\sin\omega_0\,\bm e_1-D_2(k_0(\pi-\omega_0))\right\|^2\ge \sum_{i=1}^m A_i^2.
\end{aligned}
\end{equation}
For $p>0$, equality holds if and only if $\sum_{k=-L}^L\bm d_k\mathrm e^{ikk_0\omega_0}=\cos\omega_0\,\bm e_0+\sin\omega_0\,\bm e_1$ and $\sum_{k=-L}^L\bm d_k\mathrm e^{ikk_0(\pi-\omega_0)}=-\cos\omega_0\,\bm e_0+\sin\omega_0\,\bm e_1$. For \(p=0\), only the second condition is required.
Let $z_+=k_0\omega_0$ and $z_-=k_0(\pi-\omega_0)$. Since $z_+\not\equiv z_-\pmod{2\pi}$, the function
\[
h(z)=\frac{\cos(z-z_+)-\cos(z_--z_+)}{1-\cos(z_--z_+)}
\]
satisfies $h(z_+)=1$ and $h(z_-)=0$. Thus, $D_2(z)=\cos\omega_0[2h(z)-1]\bm e_0+\sin\omega_0\,\bm e_1$ attains the lower bound in \eqref{loss_2.2} and is admissible for $L\geq 1$.

In summary, combining \eqref{loss_1}, \eqref{loss_2.1}, and \eqref{loss_2.2}, the minimum of \eqref{loss_fourier} is
\begin{equation*}
\min \mathcal E(E_2,D_2)=\sum_{i=1}^m A_i^2+4p(1-p)\cos^2\omega_0-\max\{4p(1-p)\cos^2\omega_0,\max_{1\leq i\leq m}A_i^2\}.
\end{equation*}
If $4p(1-p)\cos^2\omega_0>\max_{1\leq i\leq m}A_i^2$, the minimum can be obtained with $\bm{k}=(1,0,\cdots,0)^\top$, and $D_2(z)=\bm{e}_0\cos z+\bm{e}_1\sin\omega_0$, and the two states are identified. If $4p(1-p)\cos^2\omega_0<\max_{1\leq i\leq m}A_i^2$, the minimum can be obtained with $k_0=0$, $k_{i^*}=1$ for some $i^*\in \arg\max_i A_i$, $k_j=0\;(j\ne i^*,\ 1\le j\le m)$, $\bm d_0=(2p-1)\cos\omega_0\,\bm e_0+\sin\omega_0\,\bm e_1$, $\bm d_1
=\left(0,\ldots,0,A_{i^*}/2,
-iA_{i^*}/2,0,\ldots,0\right)^\top$, $
\bm d_{-1}=\left(0,\ldots,0,A_{i^*}/2,iA_{i^*}/2,0,\ldots,0\right)^\top$, and $\bm{d}_k=\bm0\;(2\le |k|\le L)$.
In \(\bm d_{\pm1}\), the nonzero entries occupy the $(2i^*+1)$-th and $(2i^*+2)$-th entries. In this case, the encoder fails to identify the two states.
If $4p(1-p)\cos^2\omega_0=\max_{1\leq i\leq m}A_i^2$, both constructions attain the minimum.

\clearpage
\section{Trp-cage}
\subsection{Selected Observables}
\begin{figure}[h!]
    \centering
    \includegraphics[width=\linewidth]{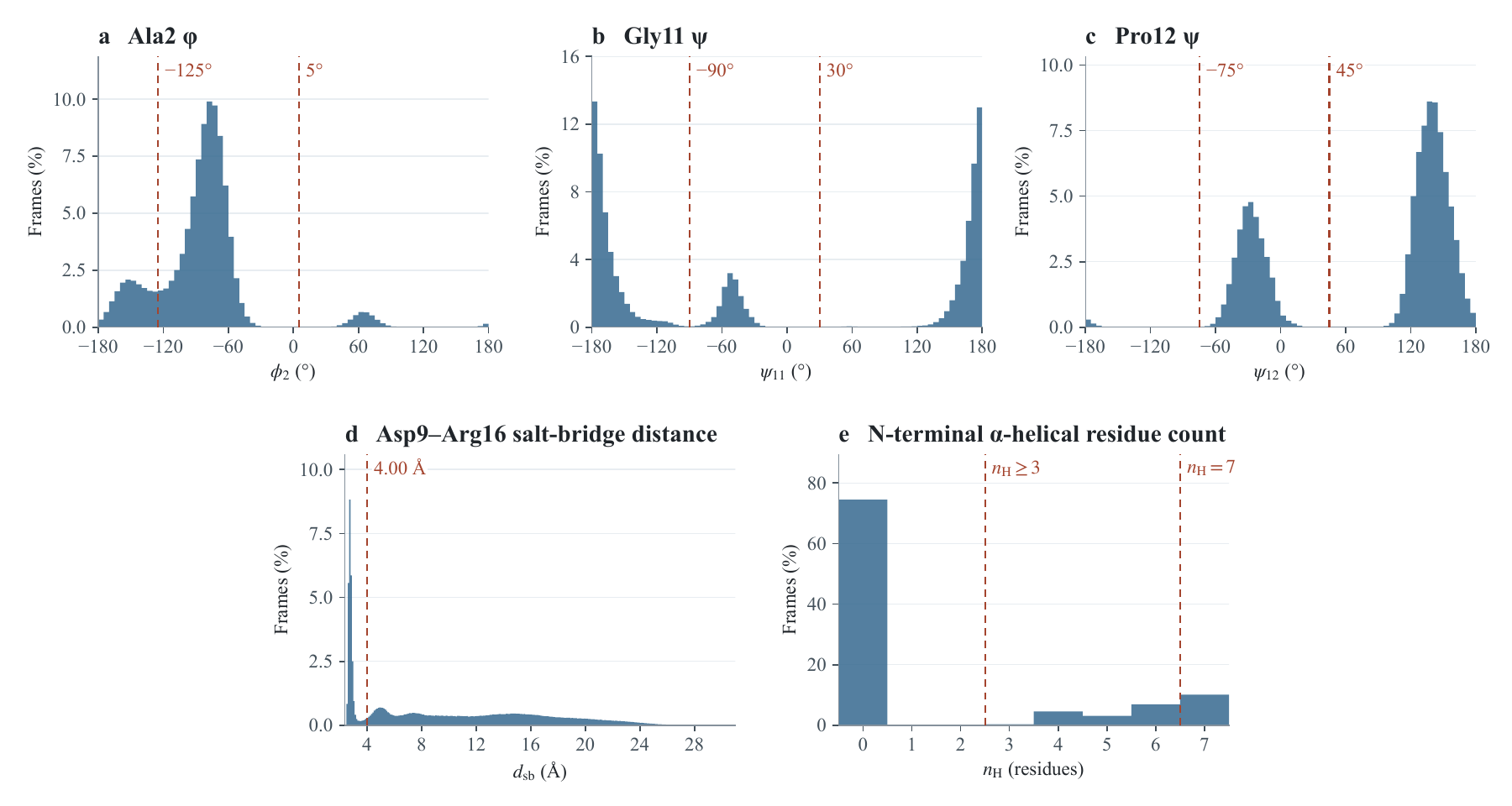}
    \caption{\textbf{Histograms of Selected Descriptors for Trp-cage}. Histograms of the five descriptors used to define States A--H, pooled over all frames. Dashed lines mark the assignment cutoffs.}
    \label{trpcage_histograms}
\end{figure}

For each frame, $n_{\mathrm{H}}$ counts residues 2--8 assigned DSSP code H using the Python package \texttt{MDTraj}. The salt-bridge distance $d_{\mathrm{sb}}$ is the shortest of the six distances between
Asp9 oxygens (OD1, OD2) and Arg16 nitrogens (NE, NH1, NH2), in \AA. Pairwise Pearson correlations among the five descriptors are reported in Table~\ref{tab:trpcage_descriptor_correlations}, and their marginal histograms with state-assignment cutoffs are shown in Fig.~\ref{trpcage_histograms}.

\subsubsection{Correlation Analysis}

\begin{table}[h!]
    \centering
    \caption{Pairwise Pearson correlation coefficients among the five structural observables used to define the trp-cage conformational states in the main text. Dihedral angles were wrapped to $[-180^\circ, 180^\circ)$. Off-diagonal entries with $|r|\ge 0.4$ are highlighted in bold.}
    \label{tab:trpcage_descriptor_correlations}
    \setlength{\tabcolsep}{1.0em}
    \begin{tabular}{l r r r r r}
    \toprule
    \textbf{Observable} & \textbf{Ala2 $\phi_2$} & \textbf{Gly11 $\psi_{11}$} & \textbf{Pro12 $\psi_{12}$} & \textbf{$n_{\mathrm{H}}$} & \textbf{$d_{\mathrm{sb}}$} \\
    \midrule
    \rowcolor{black!6}
    Ala2 $\phi_2$      & $1.000$  & $-0.014$ & $-0.064$ & $0.135$           & $-0.064$ \\
    Gly11 $\psi_{11}$  & $-0.014$ & $1.000$  & $0.080$  & $-0.127$          & $0.015$ \\
    \rowcolor{black!6}
    Pro12 $\psi_{12}$  & $-0.064$ & $0.080$  & $1.000$  & $\mathbf{-0.513}$ & $0.344$ \\
    $n_{\mathrm{H}}$   & $0.135$  & $-0.127$ & $\mathbf{-0.513}$ & $1.000$  & $\mathbf{-0.422}$ \\
    \rowcolor{black!6}
    $d_{\mathrm{sb}}$  & $-0.064$ & $0.015$  & $0.344$  & $\mathbf{-0.422}$ & $1.000$ \\
    \bottomrule
    \end{tabular}
\end{table}

\subsubsection{State Assignments}
\clearpage

\subsection{Training Details}
For the trp-cage SI-pUMAP results presented in the main text, we use every 30th saved frame ($34{,}800$ frames) in the trp-cage dataset. The nonparametric UMAP embedding uses spectral initialization, $k=1000$, $d_m=0.8$, the Euclidean metric, and $500$ epochs. We then minimize the pretraining objective $\mathcal{L}_{\text{MSE}}$ introduced in the main text for $300$ epochs with a batch size of $4096$ frames and total gradient norm clipping at $4.0$.
Next, the DNN is refined for $200$ epochs according to Eq.~\eqref{batch-loss} of the main text with $k=1000$, $d_m=0.8$, and $\gamma=10^{-3}$. Each epoch uses $50{,}000$ positive pairs sampled from $p_{ij}$ and $50{,}000$ negative pairs sampled from $q_{ij}$. A full batch contains $4096$ pairs of each type, and we clip each gradient component to $[-4,4]$. Both stages use Adam with an initial learning rate of $10^{-3}$. The scheduler halves the learning rate on a loss plateau, with patience of $10$ epochs in pretraining and $5$ in refinement and a minimum learning rate of $10^{-7}$.

For the trp-cage autoencoder and Deep-TICA baselines in the main text, we use every 30th saved frame and an $80:20$ training--validation split. The autoencoder adopts an encoder with three hidden layers ($256$--$128$--$32$) and a mirrored decoder, with $\tanh$ activations. We split the frames randomly and use a batch size of $4096$ frames.
The DNN in Deep-TICA uses three hidden layers ($256$--$128$--$64$) and $\tanh$ activations. We split the trajectory into contiguous training and validation blocks and use one full batch of time-lagged pairs per training epoch. The lag time is $900$ ns. We train both models with Adam for up to $300$ epochs, using an initial learning rate of $10^{-3}$ and early stopping with a patience of $30$ epochs on the validation loss. When the validation loss plateaus, the scheduler multiplies the learning rate by $0.5$ for the autoencoder and $0.7$ for Deep-TICA, with a patience of $10$ epochs and a minimum learning rate of $10^{-7}$.

\subsection{Preservation of Variance and Slow Modes}
\begin{figure}[h!]
    \centering
    \includegraphics[width=0.6\linewidth]{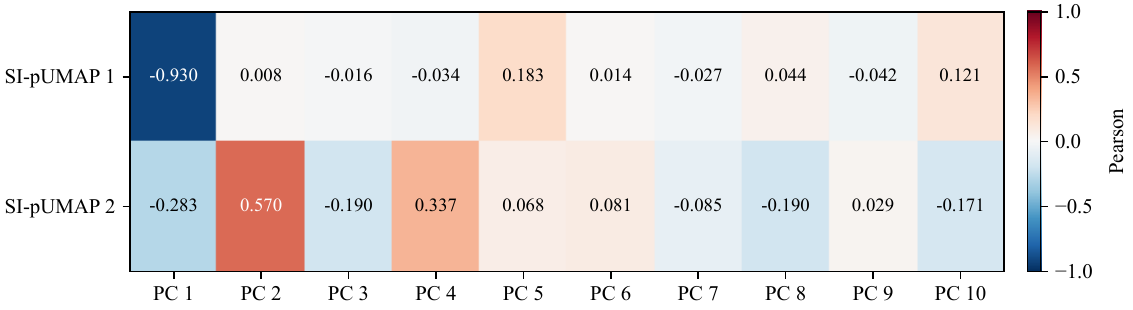}
    \par\vspace{0.5em}
    \includegraphics[width=0.6\linewidth]{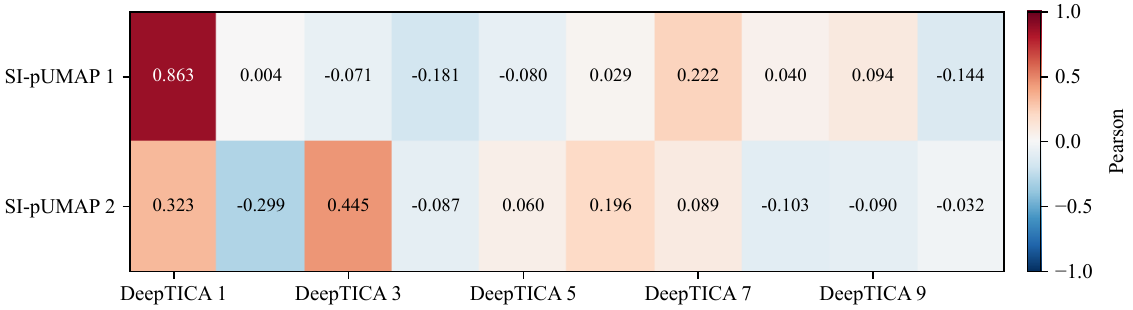}
    \caption{\textbf{Pearson Correlation Matrices for Trp-cage}. The SI-pUMAP DNN, PCA, and Deep-TICA DNN are trained using every 30th frame. Pearson correlation coefficients between the two SI-pUMAP coordinates and the first ten PCA components (top) or Deep-TICA components (bottom) are computed over all the frames.}
    \label{trpcage_pearson}
\end{figure}

Pearson correlation matrices between the two SI-pUMAP coordinates and the leading ten PCA and Deep-TICA components are shown in Fig.~\ref{trpcage_pearson}.
The first SI-pUMAP coordinate correlates strongly with both the leading principal component (PC~1, $r = -0.930$) and the slowest kinetic mode (Deep-TICA~1, $r = 0.863$), while the second coordinate shows moderate correlations with PC~2 ($r = 0.570$), PC~4 ($r = 0.337$), and Deep-TICA~1--3 ($r = 0.323$, $-0.299$, and $0.445$, respectively).
Although SI-pUMAP relies solely on static structural neighborhoods without temporal lag information, it thus recovers substantial overlap with the slowest global folding--unfolding mode identified by Deep-TICA.
In an equilibrium ensemble, free-energy basins separated by slow kinetic barriers naturally form sparsely connected neighborhoods in configuration space, allowing the neighborhood-preserving objective and its graph-Laplacian spectral initialization to align with the dominant slow transition while still resolving the finer folded and unfolded substates.

\clearpage
\section{Villin Headpiece}
\subsection{Selected Observables}
\begin{figure}[h!]
    \centering
    \includegraphics[width=\linewidth]{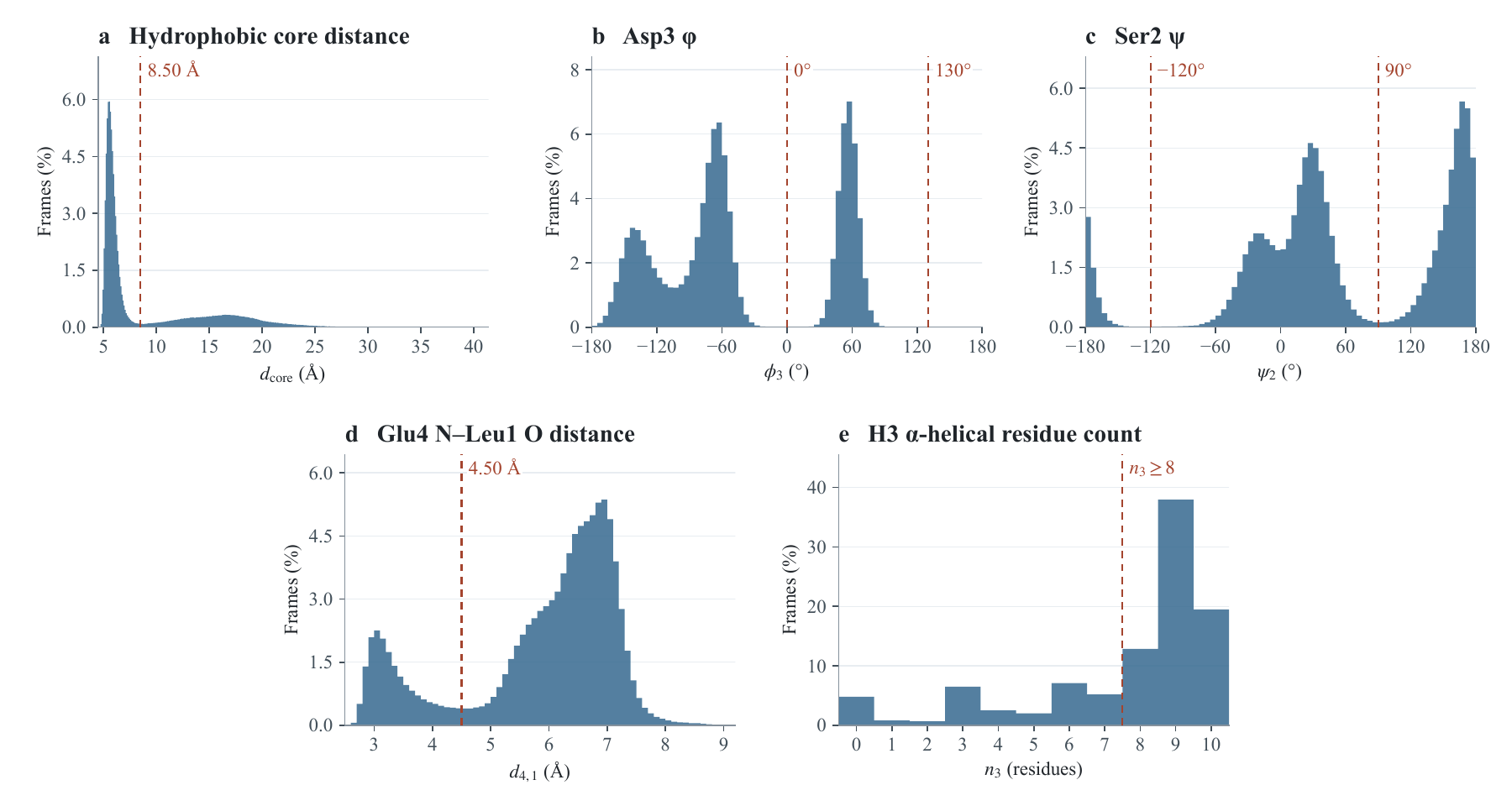}
    \caption{\textbf{Histograms of Selected Descriptors for Villin Headpiece}. Histograms of the five descriptors used to define States A--J, pooled over all frames. Dashed lines mark the assignment cutoffs.}
    \label{villin_histograms}
\end{figure}

The core distance $d_{\mathrm{core}}$ is the largest pairwise distance among the Phe6, Phe10, and Phe17 aromatic ring centroids, each computed as the mean position of its six ring carbons. The C-terminal helix count $n_{\mathrm{H3}}$ counts residues 23--32 assigned DSSP code H by \texttt{MDTraj}.
The N-cap distance $d_{4,1}$ is measured between the Glu4 backbone N and Leu1 carbonyl O. Pairwise Pearson correlations among the five descriptors are reported in Table~\ref{tab:villin_descriptor_correlations}, and their marginal histograms with state-assignment cutoffs are shown in Fig.~\ref{villin_histograms}.

\subsubsection{Correlation Analysis}

\begin{table}[h!]
    \centering
    \caption{Pairwise Pearson correlation coefficients among the five structural observables used to define the villin headpiece conformational states in the main text. Dihedral angles were wrapped to $[-180^\circ, 180^\circ)$. Off-diagonal entries with $|r|\ge 0.4$ are highlighted in bold.}
    \label{tab:villin_descriptor_correlations}
    \setlength{\tabcolsep}{1.0em}
    \begin{tabular}{l r r r r r}
    \toprule
    \textbf{Observable} & \textbf{Asp3 $\phi_3$} & \textbf{Ser2 $\psi_2$} & \textbf{$d_{4,1}$} & \textbf{$d_{\mathrm{core}}$} & \textbf{$n_{\mathrm{H3}}$} \\
    \midrule
    \rowcolor{black!6}
    Asp3 $\phi_3$        & $1.000$  & $0.073$  & $-0.261$ & $-0.395$          & $0.261$ \\
    Ser2 $\psi_2$        & $0.073$  & $1.000$  & $0.180$  & $-0.107$          & $0.060$ \\
    \rowcolor{black!6}
    $d_{4,1}$            & $-0.261$ & $0.180$  & $1.000$  & $-0.013$          & $-0.013$ \\
    $d_{\mathrm{core}}$  & $-0.395$ & $-0.107$ & $-0.013$ & $1.000$           & $\mathbf{-0.565}$ \\
    \rowcolor{black!6}
    $n_{\mathrm{H3}}$    & $0.261$  & $0.060$  & $-0.013$ & $\mathbf{-0.565}$ & $1.000$ \\
    \bottomrule
    \end{tabular}
\end{table}

\subsubsection{State Assignments}
\clearpage

\subsection{Training Details}
For the villin SI-pUMAP results presented in the main text, we use every 30th saved frame ($n=50{,}869$). We obtain the pretraining targets by running nonparametric UMAP with spectral initialization, $k=1000$, $d_m=0.8$, the Euclidean metric, and $500$ epochs. We minimize the pretraining objective $\mathcal{L}_{\text{MSE}}$ introduced in the main text for $300$ epochs with a batch size of $4096$ frames and total gradient norm clipping at $4.0$. We then refine the DNN for $200$ epochs using Eq.~\eqref{batch-loss} of the main text with the same $k$ and $d_m$ and with $\gamma=10^{-3}$. In each epoch, we sample $50{,}000$ positive pairs from $p_{ij}$ and $50{,}000$ negative pairs from $q_{ij}$. A full batch contains $4096$ pairs of each type, and we clip each gradient component to $[-4,4]$. Both DNN stages use Adam with an initial learning rate of $10^{-3}$. The scheduler halves the learning rate when the training loss plateaus, with patience of $10$ epochs for pretraining and $5$ for refinement and a minimum learning rate of $10^{-7}$.

For the villin autoencoder and Deep-TICA baselines in the main text, we use every 30th saved frame and an $80:20$ training--validation split. The autoencoder uses an encoder with three hidden layers ($256$--$128$--$32$) and a mirrored decoder, with $\tanh$ activations. We split the frames randomly and use a batch size of $4096$ frames.
The Deep-TICA DNN uses three hidden layers ($256$--$128$--$64$) with $\tanh$ activations. We split the trajectory into contiguous training and validation blocks and use all training time-lagged pairs in a single batch per epoch. The lag time is $180$ ns. We use Adam with an initial learning rate of $10^{-3}$ and train for up to $300$ epochs for the autoencoder and $400$ for Deep-TICA. Early stopping monitors the validation loss with a patience of $30$ and $15$ epochs, respectively. On a validation-loss plateau, the scheduler multiplies the learning rate by $0.5$ with a patience of $10$ epochs for the autoencoder and by $0.7$ with a patience of $5$ epochs for Deep-TICA. The minimum learning rate is $10^{-7}$.

\subsection{Preservation of Variance and Slow Modes}
\begin{figure}[h!]
    \centering
    \includegraphics[width=0.6\linewidth]{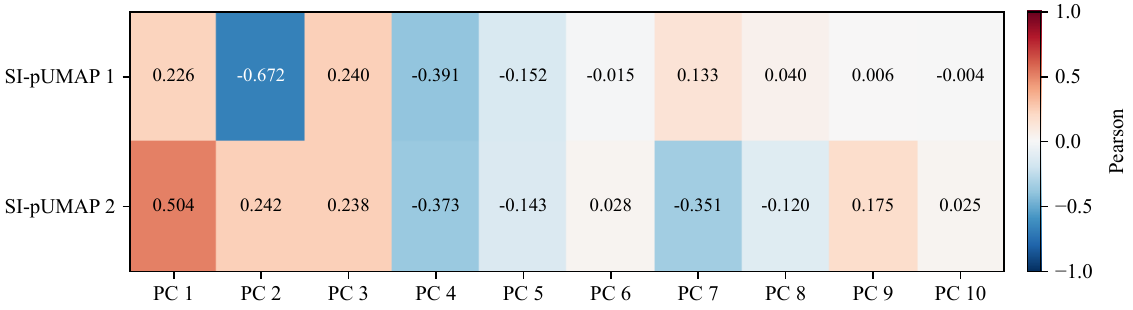}
    \par\vspace{0.5em}
    \includegraphics[width=0.6\linewidth]{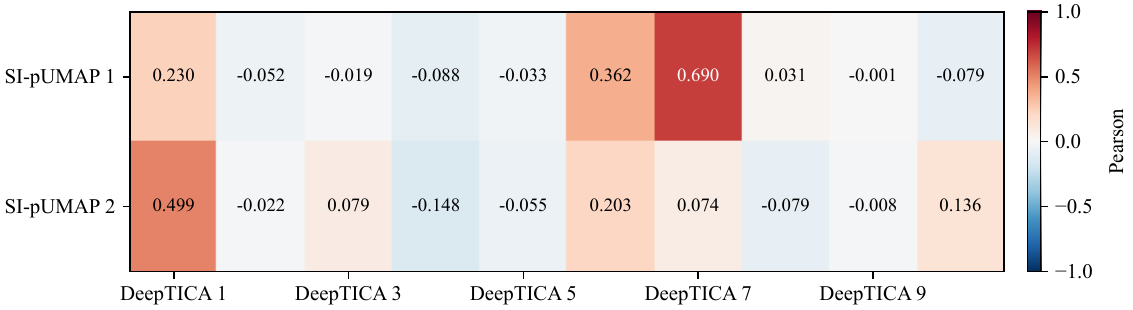}
    \caption{\textbf{Pearson Correlation Matrices for Villin Headpiece}. The SI-pUMAP DNN, PCA, and Deep-TICA DNN are trained on every 30th frame. Pearson correlation coefficients between the two SI-pUMAP coordinates and the first ten PCA components (top) or Deep-TICA components (bottom) are computed over all the frames.}
    \label{villin_pearson}
\end{figure}

Pearson correlation matrices between the two SI-pUMAP coordinates and the leading ten PCA and Deep-TICA components are shown in Fig.~\ref{villin_pearson}.
Here, coordinate-wise linear correlations with the slowest global mode (Deep-TICA~1) and leading variance direction (PC~1) are moderate---$r = 0.499$ and $r = 0.504$ with SI-pUMAP~2, and $r = 0.230$ and $r = 0.226$ with SI-pUMAP~1---while correlations with Deep-TICA~2--5 remain weak ($|r| \le 0.148$).
This weaker linear alignment reflects the nonlinear geometry of the villin headpiece SI-pUMAP embedding in the main text: SI-pUMAP places the extended-core ensemble (States~I and J) in an upper-central region surrounded radially by the compact-core substates (States~A--H), so the slow core-opening transition captured by Deep-TICA~1 is resolved nonlinearly in the 2D plane rather than along a single Cartesian axis.
Meanwhile, SI-pUMAP~1 correlates strongly with PC~2 ($r = -0.672$) and with higher-order kinetic modes, notably Deep-TICA~7 ($r = 0.690$) and Deep-TICA~6 ($r = 0.362$).
Because SI-pUMAP is not filtered by a single lag time, it embeds both the slow global core-opening separation and faster, structurally distinct local rearrangements among compact-core substates, complementing the kinetic filtering of Deep-TICA.

\end{document}